# Familiarity is not verification:
# Validating a balanced AI knowledge scale (AIKI-12)

Katherine Ognyanova[1], Jianing Li, Eunbin Ha
Rutgers University

## Abstract

As artificial intelligence becomes part of daily life, research can benefit from understanding the distribution and structure of public knowledge about it. Here, we introduce the *AI Knowledge Inventory* (AIKI-12). This short scale designed for general population surveys includes 12 true/false statements about AI capabilities, mechanisms of work, and consequences. Items were selected in a pretest ($N = 526$) and validated in a national survey of US adults ($N = 5,154$).

Analyses uncovered two distinct dimensions of AI knowledge: recognizing true statements (familiarity) and rejecting false ones (verification). Interest in AI and frequency of AI use were associated with higher familiarity but lower verification, while analytical thinking was linked to a better ability to tell true from false claims. People who recognized more true statements tended to trust, approve of, and rely on AI more. In contrast, those who rejected more false statements scored lower on trust, approval, and reliance metrics.

## Introduction

In recent years, artificial intelligence (AI) has become an important part of everyday life. People encounter it when they search for information, read the news, spend time on social media, or do personal and professional writing. As AI systems shape more of our information environment, what the public knows about them becomes increasingly important. Knowledge of AI may influence how people use it, whether they trust it, and how they evaluate AI-generated content. It can also shape their views on how technology should be regulated.

Research on AI literacy has grown rapidly and produced a range of new frameworks (Long & Magerko, 2020; Ng et al., 2021). Still, most existing instruments are not well suited for measurement focused on the general public. Many rely on self-reports, asking respondents to rate their own understanding of AI. Objective tests do exist, but they tend to be long and technical (Markus et al., 2025; Soto-Sanfiel et al., 2025). Researchers often need something different: a short, objective, and accessible measure that can be included in a general-population survey.

In this paper, we introduce and validate the *AI Knowledge Inventory* (AIKI-12), a 12-item measure designed with the general public in mind. The inventory covers three content domains: *capabilities*, *mechanisms*, and *consequences* of AI. We selected the included items in a pretest ($N = 526$) and validated the scale in a national survey of 5,154 US adults. The structural results were replicated in an independent survey of New Jersey residents (N = 1,629).

[1] Corresponding author, contact at katya.ognyanova@rutgers.edu

The scale performed well on standard criteria for item quality and reliability. Its balanced design, with an equal number of true and false statements, allowed us to better evaluate knowledge structure. Items clustered together by the direction of the correct answer rather than by their content domains. Recognizing true statements and rejecting false ones formed two weakly correlated dimensions, which we refer to as *familiarity* and *verification*. The two dimensions had different predictors: interest in AI was associated with higher familiarity but lower verification, while analytical thinking was associated more closely with verification than familiarity. The two dimensions also had opposite associations with trust in AI, approval of AI tasks, reliance on AI advice, and excitement about AI, while worry about AI was positively associated with both.

This study has three contributions. First, it offers a short, objective, and accessible measure of AI knowledge, validated in a large national sample. Second, it shows that when item keying is balanced, AI knowledge does not form a single dimension. This finding has implications for how existing measures are interpreted. Third, it provides practical guidance on scoring and reporting the scale, including when to use the total score and when to examine the two subscales separately.

# Literature review

## Conceptualizing AI knowledge

We study AI knowledge as a core component of AI literacy. AI literacy has been defined as “*a set of competencies that enables individuals to critically evaluate AI technologies; communicate and collaborate effectively with AI; and use AI as a tool online, at home, and in the workplace*” (Long & Magerko, 2020, p. 2). It has garnered widespread attention as AI exerts growing influence across sectors including education, health, journalism, politics, and personal relationships. Extant scholarship has conceptualized AI literacy as including a cognitive dimension, *AI knowledge*, and a behavioral one, *AI skills* (Ng et al., 2021). AI knowledge includes factual beliefs and cognitive assessments about the technology. It lays the groundwork for AI skills, the abilities to apply AI, use it to carry out specific tasks, or create AI products.

Research has developed various frameworks to map the landscape of AI literacy. Long and Magerko (2020) grouped seventeen competencies under five themes: “what is AI,” “what can AI do,” “how does AI work,” “how should AI be used,” and “how do people perceive AI.” This widely cited framework synthesized the then-sparse literature on AI education and distilled competencies that span the spectrum from technical (e.g., machine learning, robotics) to relatively non-technical aspects of AI (e.g., a high-level understanding of computer decision-making and the role of humans). The framework was later adapted by Soto-Sanfiel et al. (2025) to develop the Scale of Artificial Intelligence Literacy for All (SAIL4ALL), a battery of true/false items that can be administered in a survey.

Another conceptual framework of AI literacy came from Ng et al. (2021), who used Bloom’s taxonomy to group AI literacy into four areas: “know and understand AI,” “use and apply AI,” “evaluate and create AI,” and “AI ethics.” Like Long and Magerko (2020), Ng et al. (2021) focused on K-12 and higher education, and identified overlapping themes on basic AI functions and ethics. Compared to Long and Magerko (2020), however, Ng et al. (2021) developed the behavioral, skill aspect of AI literacy (using, applying, evaluating, and creating AI) more than its cognitive, knowledge aspect, generating detailed recommendations on fostering AI skills in educational settings.

Because AI skills are hard to measure comprehensively in a single study session, research that adopted Ng et al.’s (2021) framework sometimes uses subjective, self-report items to measure AI literacy. For example, the Meta AI Literacy Scale (MAILS) by Carolus et al. (2023) incorporated this framework as part of a broader scale that includes “understand AI,” “detect AI,” “apply AI,” “create AI,” and “AI ethics.” Respondents rate themselves on items such as “I know the most important concepts of the topic ‘artificial intelligence’” (understand AI) and “I can operate AI applications in everyday life” (apply AI). Markus et al. (2025) built on Carolus et al. (2023) to develop the AI Competency Objective Scale (AICOS), an objective test covering the same five dimensions as MAILS, with generative AI added as a sixth. Its generative AI items are multiple-choice questions about the definition, uses, model selection, and risks of generative AI. Another widely cited subjective scale (Wang et al., 2023) developed similar dimensions, with self-report items on the “awareness,” “usage,” “evaluation,” and “ethics” of AI.

While these frameworks differ in their focus and orientation, they converge on three broad dimensions of what it means to be knowledgeable about AI. The first is knowing about the capabilities of AI. This includes “what is AI” and “what AI can do” in Long and Magerko (2020) and Soto-Sanfiel et al. (2025), part of “know and understand AI” in Ng et al. (2021), “understand AI” and “detect AI” in Carolus et al. (2023) and Markus et al. (2025), and “awareness” in Wang et al. (2023). Despite the variety of labels, these frameworks agree on the need to recognize AI’s presence across contexts and to know what AI can and cannot do.

The second dimension is knowing about the mechanisms of AI. This includes “how does AI work” and “how do people perceive AI” (programmability) in Long and Magerko (2020) and Soto-Sanfiel et al. (2025), part of “know and understand AI” and “evaluate and create AI” in Ng et al. (2021), and “evaluation” in Wang et al. (2023). This dimension emphasizes understanding the underlying logic of how AI works and the quality of its output, including how AI collects and processes information, how it is trained and tailored, and how it generates output.

The third dimension is knowing about the consequences of AI. This includes “how should AI be used” in Long and Magerko (2020) and Soto-Sanfiel et al. (2025), as well as the ethics dimension in Ng et al. (2021), Carolus et al. (2023), Markus et al. (2025), and Wang et al. (2023). It captures knowledge about the implications of AI for people and society, including privacy, transparency, bias, and fairness. These three dimensions correspond to the three content domains of the AIKI-12: *Capability* (what AI can do), *Mechanism* (how it works), and *Consequences* (its social effects and risks).

Because our theoretical and methodological focus is AI *knowledge*, the cognitive assessment of AI that can be reliably measured, we intentionally exclude from our framework the dimensions that solely capture AI *skills*, including self-reported behaviors associated with applying or creating AI. We next turn to the operationalization of AI knowledge, and to the need for an accessible, objective knowledge measure for the general public, one that can be particularly useful to communication researchers.

## Operationalizing AI knowledge

### *Objective vs. subjective knowledge*

Research distinguishes two separate components of knowledge: an objective and a subjective one. While subjective knowledge reflects “what individuals perceive that they know,” objective knowledge represents “what is actually stored in memory” (Brucks, 1985, p. 2). Prior work indicates that objective and subjective knowledge may have different antecedents (Park et al., 1994) and play different roles in motivating subsequent behavior (Lee et al., 2022). The two constructs are not unrelated: they are conceptually distinct yet empirically intertwined. Studies have found considerable variation in the relationship between the two forms of knowledge, with correlations ranging from small to relatively strong (e.g., Ellen, 1994; Raju et al., 1995; Selnes & Grønhaug, 1986). A meta-analysis (Carlson et al., 2009) found an overall moderate positive association between them, while showing that the correspondence depends on contextual and measurement factors. Subjective knowledge may thus reflect objective knowledge to some extent, but the two should not be treated as substitutes.

This raises the question of whether individuals accurately judge their own knowledge, which is addressed in research on knowledge calibration. Synthesizing the calibration literature, Alba and Hutchinson (2000) concluded that a close match between the two forms of knowledge is uncommon, and that systematic miscalibration is present, generally in the form of overconfidence and occasionally underconfidence. Overestimation has been associated with metacognitive deficits that make it difficult to recognize inferior or superior performance in one’s own and others’ judgments (Kruger & Dunning, 1999). Systematic miscalibration also arises in the context of AI. Individuals show discrepancies between their objective and subjective AI knowledge, with distinct patterns that may include both underestimation and overestimation (Zhang et al., 2026). What we think we know about AI, therefore, does not necessarily correspond to what we actually know about it.

Despite this discrepancy, prior research on AI knowledge has often focused on instruments that measure subjective knowledge (e.g., MAILS, Carolus et al., 2023; SNAIL, Laupichler et al., 2023). In line with the growing need to measure what people actually know, recent studies have begun to develop objective scales of AI knowledge, such as AICOS and SAIL4ALL (Hornberger et al., 2023; Markus et al., 2025; Soto-Sanfiel et al., 2025). This body of work, however, remains limited in its accessibility and scope. To fill the gap, our study aims to provide an instrument that effectively assesses objective AI knowledge in the general public.

### *General vs. specialist knowledge*

A second challenge social science researchers face when assessing AI knowledge is that existing objective measures devote a substantial portion of their items to technical knowledge. While such items are useful for differentiating specialists from non-specialists, they can obscure the full spectrum of AI knowledge among non-specialists, who make up most of the general population. Our analysis of two widely cited objective AI knowledge scales shows that SAIL4ALL (Soto-Sanfiel et al., 2025) scores at a 12th-grade reading level, as do AICOS (Markus et al., 2025) and its 12-item short form, AICOS-S (Markus et al., 2026). In comparison, our scale scores at a 6th-grade reading level, making it far more accessible to the general public (see Supplementary Materials, Section B3).

The challenge of using specialist knowledge items with the general public is particularly acute for the mechanisms dimension. For example, AICOS assesses knowledge of AI mechanisms through items on supervised and unsupervised learning, deep learning, and natural language processing, as well as specific types of models such as decision trees, k-nearest neighbors, neural networks, and reinforcement learning (e.g., “Decide which AI-based method the following description is based on: This learning method has no manually labeled training data or human-named target categories. The algorithm independently transforms patterns in the data into representations that make sense to it. a) Supervised Learning, b) Unsupervised Learning, c) Semi-Supervised Learning, d) Unstructured Learning.”). To a lesser extent, SAIL4ALL items involve deep learning, decision trees, and Bayesian networks, as well as training and testing sets (e.g., “Examples of knowledge representation include decision trees and Bayesian networks”).

We argue that researchers can benefit from a measure that assesses the necessary components of AI knowledge in a way that is accessible to the general public. Achieving this aim involves translating specialist terms from AI and data science into concepts and interactions that an ordinary user, or non-user, can easily understand. For example, to assess knowledge of how AI represents information, we ask whether “AI sees words and images the same way as a human does.” Likewise, we assess knowledge of the nondeterministic nature of AI systems by asking whether “AI can give different answers to the same question at different times.”

### *Accurately vs. inaccurately keyed items*

A third design question concerns the direction in which items are keyed. In a true/false or accurate/inaccurate format, respondents answer correctly by endorsing true statements and rejecting false ones. A scale that consists mostly of true statements therefore rewards a general readiness to agree. Researchers working in the area of education identified this problem decades ago. Cronbach (1942, 1946), for instance, showed that people differ in their tendency to answer “true” when uncertain. Moreover, those differences could considerably affect their scores on true-false tests. Survey researchers have also documented acquiescence biases across many types of measures. These tendencies are more pronounced among respondents with lower education or cognitive engagement (Krosnick, 1999). The standard solution to this challenge is to balance a measure with an equal number of items keyed in both directions. This ensures that an agreement tendency would not inflate the total scores and could be modeled separately (Billiet & McClendon, 2000; Paulhus, 1991).

Balanced keying may be especially important when examining levels of knowledge about an emerging technology. Public information about AI includes vast amounts of claims about its capabilities, as well as promotional messages and apocalyptic forecasts. Much of what people need to know may therefore involve recognizing which plausible-sounding claims are in fact not true.

There is also reason to expect that accepting a true claim and rejecting a false one rely on different cognitive processes. Comprehending a statement seems to involve provisionally accepting it. On the other hand, rejecting a statement requires additional and more cognitively demanding processing (Gilbert, 1991; Gilbert et al., 1993). We also know that repeated exposure can make statements feel familiar, and familiar statements are more likely to be judged as true. This happens even when people have prior knowledge that contradicts those statements (Dechêne et al., 2010; Fazio et al., 2015; Hasher et al., 1977). Rejecting a false claim, in contrast, requires what Sperber et al. (2010) call *epistemic vigilance*: evaluating information based on what we know about its content and source. As a result of all this, a battery that includes mostly true statements may reflect recognition and a willingness to agree, yet still not capture the ability to identify false claims.

Existing AI knowledge scales deal with this challenge in different ways. Multiple-choice instruments such as AICOS (Markus et al., 2025) avoid the problem by not using a true/false format, but at the cost of length. Participants in that scale’s validation study took a median of nearly 22 minutes to complete the test. True/false instruments do have this problem, yet are often unbalanced. In the item list published with SAIL4ALL (Soto-Sanfiel et al., 2025), only 11 of 52 statements are false, and two of its four thematic blocks include only true or only false statements. For the AIKI-12, we wrote an equal number of true and false statements within each content domain. Beyond controlling for agreement tendencies, this design allows us to examine whether recognizing true statements and rejecting false ones reflect a single dimension of AI knowledge.

### *Parsimony*

In survey design, developing a concise and parsimonious measure is a central concern. Studies in survey methodology have shown that questionnaire length can affect the quality of responses. Later parts of a survey are more likely to show quicker, less detailed responses and a greater tendency toward straight-lining, indicating lower response quality (Galesic & Bosnjak, 2009; Herzog & Bachman, 1981). Longer surveys can also increase skip rates, a key empirical indicator of respondent fatigue (Jeong et al., 2023). Fatigue accumulates over the course of a survey, since answering questions requires continuous cognitive work. As fatigue increases, respondents are more likely to satisfice, offering a merely satisfactory or seemingly reasonable answer with minimal effort (Krosnick, 1999). Brief and parsimonious instruments help prevent fatigue and satisficing, and improve response quality.

Existing objective scales of AI knowledge, however, tend to be long. AICOS was developed with 51 multiple-choice items, and SAIL4ALL includes more than 50 items across four areas of knowledge (Markus et al., 2025; Soto-Sanfiel et al., 2025). Some researchers are concerned that short scales may compromise validity, but prior research indicates that the validity of short scales can be comparable to that of longer ones (Thalmayer et al., 2011). Recognizing the need for efficient assessment, Markus et al. (2026) have recently introduced a 12-item short version of AICOS, the AICOS-S. Given the importance of parsimony, our aim was to develop a brief, balanced, objective measure of AI knowledge.

## AI knowledge, attitudes, and trust

One key reason to measure AI knowledge is to understand how it relates to attitudes toward that technology. Research has long sought to understand whether people who know more about science or technology also tend to view it more favorably. The largely debunked deficit model of science expects greater knowledge to foster support. In the context of AI, we are still collecting evidence to help understand the link between knowledge and opinion. The keying of knowledge items matters here as well. If recognizing true claims and rejecting false ones require distinct cognitive processes, they may relate to attitudes in different ways. A total score that sums them could then obscure meaningful associations. We therefore examine how both the total score and its two subscales relate to trust in AI, approval of AI tasks, reliance on AI advice, and emotions about AI.

Drawing on these considerations, we developed the AI Knowledge Inventory (AIKI-12), a measure of objective AI knowledge designed for general-population surveys. Our analyses examine the scale’s reliability and dimensionality, as well as its relationship with potential predictors such as interest in AI, AI use, and analytical thinking. We also examine its overlap with knowledge in an unrelated domain, and its associations with trust in AI.

# Method

## Sample and data collection

The data used in this study came from two online non-probability surveys of US adults. Respondents were recruited through the PureSpectrum sample marketplace, with quotas based on census demographic benchmarks and oversamples for minority and age groups. Demographic sample composition is reported in Table SM-A.1 of the Supplementary Materials (SM). The study was approved by the Institutional Review Board at Rutgers University (protocol Pro2024001560).

The initial pretest ($N = 526$) was fielded June 3-8, 2026, and contained 32 scale item candidates. The main survey ($N = 5,154$) was fielded July 5-29, 2026. It included the final scale along with a series of AI use and attitude questions and was used for all validation analyses reported below. Post-stratification weights were created to match the sample to the US population with respect to gender, age, race, ethnicity, education, region, internet use, and living in urban, suburban, or rural areas. Following standard practice in scale validation, the analyses reported below are unweighted; Tables SM-E2.1 and SM-E2.2 repeat the main analyses with the weights applied. A total of 97% of respondents answered all 12 items of the AI Knowledge Inventory, and the measurement analyses below use the resulting 4,992 complete cases.

## The AI Knowledge Inventory (AIKI-12)

Respondents were shown 12 statements about AI and asked to rate them as “Accurate”, “Inaccurate”, or “Not sure” (Table 1). The items belong to three domains: *Capability* (what AI can do), *Mechanism* (how it works), and *Consequences* (social effects and risks). Within each domain, two statements are true and two are false. The balance of accurate and inaccurate statements is an important scale design feature. It allows us to separate knowledge content from response direction, a distinction that many existing AI knowledge batteries confound by using predominantly accurate-keyed items.

The pretest survey fielded 32 candidate statements in the same response format, with 5-6 accurate and inaccurate items per domain. We selected the final 12 items based on content coverage, along with item difficulty (targeting the .25–.70 range), item-total correlations, and moderate “Not sure” rates. The pretest administration and selection are described in SM Section B1. Explanation of each item’s true or false answer is provided in SM Section B2.

In the main survey, the scale appeared as a matrix question with randomized item order. The matrix also included an additional attention check question: *To show you are paying attention, please select “Not sure” for this item.* This item was used for robustness tests reported in following sections.

Each item was scored 1 if answered correctly and 0 otherwise. *“Not sure”* responses were scored 0 and we also examined their rate separately as uncertainty in answering is of substantive interest.

We calculate three main scores per respondent:

(1) **Total score**: proportion correct from the twelve statements (**AIKI-12**)
(2) **Accurate-keyed subscale**: proportion correct of the six true statements (**AIKI-True**)
(3) **Inaccurate-keyed subscale**: proportion correct of the six false statements (**AIKI-False**)

**Table 1. The 12-item AI Knowledge Inventory (AIKI-12)**

| Item | Statement | Domain | Correct answer | Proportion correct (pretest) | Proportion correct (main) | Proportion “Not sure” (main) | Item-total r (main) |
|---|---|---|---|---|---|---|---|
| k1 | AI content can be hard to distinguish from content produced by humans | Capability | Accurate | .67 | .57 | .21 | .33 |
| k2 | AI can be used to help diagnose diseases | Capability | Accurate | .53 | .45 | .28 | .18 |
| k3 | AI can reliably determine whether online information is true | Capability | Inaccurate | .35 | .36 | .30 | .39 |
| k4 | AI can determine what is morally right or wrong | Capability | Inaccurate | .57 | .51 | .23 | .44 |
| k5 | AI can give different answers to the same question at different times | Mechanism | Accurate | .59 | .59 | .24 | .42 |
| k6 | AI reasoning is often unclear even to the people who built it | Mechanism | Accurate | .47 | .47 | .31 | .35 |
| k7 | AI uses only information verified by experts | Mechanism | Inaccurate | .44 | .40 | .30 | .48 |
| k8 | AI sees words and images the same way as a human does | Mechanism | Inaccurate | .49 | .49 | .26 | .45 |
| k9 | AI can learn things from personal data that users did not mean to share | Consequences | Accurate | .69 | .60 | .24 | .41 |
| k10 | AI can influence decisions in hiring, lending, or policing | Consequences | Accurate | .70 | .55 | .25 | .36 |
| k11 | AI decisions are always reviewed by humans before they are used | Consequences | Inaccurate | .48 | .43 | .30 | .48 |
| k12 | AI is objective and unbiased | Consequences | Inaccurate | .40 | .36 | .29 | .41 |

A proportion-correct score like AIKI-12 combines two things together. One is how well a respondent can tell true statements about AI from false ones. The other is how readily that respondent agrees with any statement at all. For example, someone who answers only “Accurate” (or only “Inaccurate”) to all twelve items will get a score of 50% on the scale, and yet show no ability at all to differentiate true from false statements.

Signal detection theory has developed a way to tell those two things apart (Green & Swets, 1966). This approach has become standard for studying the identification of true and false claims in areas where the same challenge emerges (Batailler et al., 2022).

Treating a response of “Accurate” as endorsing a statement about AI, we calculate two rates for each respondent. The *hit rate* is the proportion of true statements endorsed, and the *false-alarm rate* is the proportion of false statements endorsed. *Sensitivity* ($d'$) is the standardized distance between the two, a signal detection index which scores people higher when they are better at telling true from false statements. *Response bias* ($c$) is the negated average of the same two standardized rates: negative values mean the respondent tends to endorse any statement, while positive values suggest a tendency not to endorse. Details on calculating the $d'$ and $c$ indices are available in SM Section D1.

## Additional measures

Means and standard deviations for the measures described below are available in Table 2, and the full item wording is available in SM Section C.

**AI use.** AI *use frequency* takes the maximum reported use across seven flagship tools (ChatGPT, Gemini, Copilot, Claude, Grok, DeepSeek, and Perplexity), each ranging from 0 (Never) to 6 (Multiple times a day). AI tools used is a metric capturing the breadth of AI use across the same seven tools. It counts how many tools the respondent used at least once, ranging from 0 to 7. Tools that a respondent had not heard of were counted as never used.

**AI understanding**. Subjective AI understanding averages three agreement items: “I understand the basics of how AI works,” “I can explain how AI works to another person,” and “AI is a topic that people like me can understand” ($\alpha = .88$). Each item ranges from 1 (Strongly disagree) to 5 (Strongly agree).

**AI approval and reliance.** *Approval of AI tasks* asks how much respondents approve of using AI for each of 11 tasks (e.g. performing surgery, writing news stories, making travel arrangements). Answers range from 1 (Strongly disapprove) to 5 (Strongly approve). The items were averaged ($\alpha = .94$).

*High-stakes reliance* asks how willing respondents would be to rely on AI advice for four decisions: choosing a medical treatment, making a major financial decision, deciding how to vote on a ballot measure, and interpreting a legal document. Responses range from 1 (*I would not use AI for this*) through 2 (*Not at all willing*) to 5 (*Very willing*). The items were averaged ($\alpha = .91$).

**AI trust.** We examine four different single-item trust variables. Following the General Social Survey (GSS) practice of measuring generalized confidence in institutions, respondents reported how much confidence they have in AI “to act in the best interest of the public,” on a scale from 1 (None at all) to 4 (A great deal). Two further items asked how much participants trust companies to use AI responsibly and how much they would trust news or information written by AI, each ranging from 1 (Not at all) to 4 (A lot). A fourth item adapts a GSS generalized trust question to machines, asking whether “most machines can be trusted” or “you can’t be too careful in dealing with machines” on a scale from 1 to 10.

**AI interest.** *Interest in AI* was measured with an item ranging from 1 (Not at all interested) to 5 (Extremely interested).

**AI emotions.** Respondents rated how well specific terms describe “your feelings or emotions about AI”. Answers range from 1 (Does not describe my feelings at all) to 10 (Describes my feelings very well). The two emotions used in this study were “excited” and “worried”.

**Health and science claims.** The survey included an 8-item battery of health and science claims. This measure shared the AIKI-12 response format (*Accurate*/*Inaccurate*/*Not sure*) but required knowledge in a different content domain. It included four false statements (e.g., childhood vaccines can cause autism) and four true ones (e.g., antibiotics are not effective against viruses). This battery is used to examine respondent propensity to endorse statements regardless of their truth, as well as using it as a cross-domain validity test. We use response rates rather than scoring this as a scale: misinformation belief is based on acceptance of the four false claims, and endorsement propensity uses the rate of answering “Accurate” across all items. Response distributions for each claim are reported in Table SM-C.1.

**Analytical thinking.** We used a standard cognitive reflection item measuring the disposition to check an intuitive answer rather than accept it (Frederick, 2005). Respondents were asked: “A farmer had 15 sheep and all but 8 died. How many are left?” (Thomson & Oppenheimer, 2016). The correct answer is 8, and the intuitively available answer is 7. Of those answering, 34% gave the correct response and 64% the intuitive one. The measure is scored 1 for a correct answer and 0 otherwise.

**Control variables.** Demographic controls include gender, age, education (bachelor’s degree or higher, or not), household income from 1 (Under $25,000) to 5 ($100,000 and over), race and ethnicity, party identification, and ideology ranging from 1 (Extremely liberal) to 7 (Extremely conservative). Conspiracy thinking averages four items on hidden control of public life, such as “The people who really run the country are not known to the voters” ($\alpha = .80$). Answers range from 1 (Strongly disagree) to 5 (Strongly agree).

**Table 2. Measures used in the analyses (main survey, national sample)**

| Measure | Items | Range | M | SD |
| --- | --- | --- | --- | --- |
| AIKI-12 (AI Knowledge Inventory) | 12 | 0–1 | .48 | .26 |
| AIKI-True (Accurate-keyed subscale) | 6 | 0–1 | .54 | .33 |
| AIKI-False (Inaccurate-keyed subscale) | 6 | 0–1 | .43 | .36 |
| Health and science: total claims accepted | 8 | 0–1 | .44 | .23 |
| Health and science: false claims accepted | 4 | 0–1 | .27 | .30 |
| Confidence in AI to act in the public interest | 1 | 1–4 | 2.35 | 1.01 |

| Measure | Items | Range | M | SD |
| --- | --- | --- | --- | --- |
| Generalized machine trust | 1 | 1–10 | 5.25 | 2.62 |
| Trust companies to use AI responsibly | 1 | 1–4 | 2.39 | 0.96 |
| Trust AI-written news | 1 | 1–4 | 2.32 | 0.95 |
| Excited about AI | 1 | 1–10 | 5.00 | 3.12 |
| Worried about AI | 1 | 1–10 | 6.20 | 2.94 |
| Approval of AI tasks | 11 | 1–5 | 2.67 | 1.06 |
| High-stakes reliance on AI | 4 | 1–5 | 2.73 | 1.24 |
| Interest in AI | 1 | 1–5 | 2.97 | 1.33 |
| AI use frequency | 7 | 0–6 | 2.78 | 2.25 |
| AI tools used | 7 | 0–7 | 1.79 | 1.76 |
| Subjective AI understanding | 3 | 1–5 | 3.39 | 1.01 |
| Conspiracy thinking | 4 | 1–5 | 3.41 | 0.91 |
| Cognitive reflection (answered correctly) | 1 | 0–1 | .34 | .47 |

# Analysis

Analyses were conducted using the R language for statistical computing version 4.6.1, along with the analytical packages *lavaan*, *psych*, and *survey* (Lumley, 2004; Revelle, 2024; Rosseel, 2012).

We estimated scale reliability with Cronbach’s alpha and a bootstrap 95% confidence interval with 1,000 resamples. To examine the scale dimensionality, we first used parallel analysis and exploratory factor analysis with tetrachoric correlations and oblimin rotation. We then estimated four competing confirmatory factor analysis models using a weighted least squares mean and variance adjusted method (WLSMV) and ordered indicators. The models included (1) one general factor, (2) two factors determined by accurate/inaccurate keying, (3) three content domain factors, and (4) a four-factor model including the 3 domain areas plus an orthogonal method factor on the accurate-keyed items (see SM Section D2).

Solutions with non-positive-definite latent covariance matrices were considered to be inadmissible. For admissible solutions, we compared scaled CFI, TLI, RMSEA with its 90% confidence interval, and SRMR against conventional thresholds for adequate fit (CFI $\geq$ .90, RMSEA $\leq$ .08, SRMR $\leq$ .08; Bentler & Bonett, 1980; Browne & Cudeck, 1993; Hu & Bentler, 1999). Because the candidate models were not all nested, the comparison among them was descriptive rather than a formal test. When a model fit adequately, we also examined whether its loading pattern supported the suggested interpretation.

We also conducted a series of robustness checks, including replicating the structural analyses on an independent New Jersey survey sample, recruited separately from the national one ($N = 1,629$; 1,561 with complete knowledge responses), as well as repeating the analyses with post-stratification weights.

As reported in the results section, dimensionality analyses pointed to a scale with two dimensions defined by accurate vs. inaccurate-keyed response (true vs. false scale items). We interpreted these dimensions as two different respondent dispositions, and examined how the full scale and each subdimension were associated with other relevant AI variables.

If the two subscales (*AIKI-True* and *AIKI-False*) tapped into a single knowledge dimension, they should relate to other variables in a similar way. If, conversely, they captured distinct aspects of AI knowledge, they could have different relationships with other constructs. We therefore examined how the two subscales relate to three sets of variables: their antecedents or predictors, an unrelated knowledge domain, and AI attitudes which the knowledge scale can be expected to predict.

For the antecedents, we regressed each subscale and the total score on demographics, party, ideology, AI interest, AI use frequency, the number of AI tools used, and cognitive reflection, entered together. For the cross-domain comparison, we used the health and science claims battery. We tested whether each AI knowledge subscale predicts acceptance of the false health and science claims and rejection of the true ones, while controlling for demographics, party, ideology, and conspiracy thinking. We further examined whether the rate of endorsing claims correlates across the AI and health/science domains.

For the AI attitudes, we compared the variance explained by the total score with the variance explained by the two subscales entered together. We also examined models with quadratic terms for AI knowledge to test whether the two subscales explain the nonlinear association between knowledge and trust.

# Results

## Item and scale performance

As expected, every item in the final scale performed well. Proportions of correct responses ranged from .36 to .60, with no item near the floor or ceiling. The “Not sure” rates were between .21 and .31. Corrected item-total correlations were positive (.18-.48). The full 0-12 scale range was used and the total score was well-centered, with a negligible skew. The average respondent answered 48% of the knowledge items correctly (5.8 out of 12), with $M = .48$ and $SD = .26$. Cronbach’s alpha for the full scale was .76, with a bootstrap 95% confidence interval of [.75 to .77].

**Table 3. Reliability by scale (complete cases, N = 4,992)**

| Scale | Items | Cronbach alpha |
| --- | --- | --- |
| Total score | 12 | .76 |
| Capability (content domain) | 4 | .32 |
| Mechanism (content domain) | 4 | .52 |
| Consequences (content domain) | 4 | .49 |
| AIKI-True (six true statements) | 6 | .74 |
| AIKI-False (six false statements) | 6 | .82 |

We also examined the reliability of potential subscales (Table 3). Those with the same content domain but mixed keying barely held together (alpha range .32-.52). Subscales with the same keying but mixed in content had higher alpha (.74–.82).

In signal detection terms, respondents could separate true from false AI claims, but not very well. Their ability to differentiate the truth was lower for AI (sensitivity $d' = 0.63$) than for health and science claims ($d' = 0.86$). Response bias was mildly positive ($c = 0.22$), which would suggest a slight tendency against saying a claim was accurate. This was not because respondents were likely to reject claims, but because of their tendency to select “Not sure”. When they did choose a side, they picked “Accurate” more often than “Inaccurate” (57% vs. 43%).

## Scale dimensionality

Parallel analysis suggested two dimensions for the scale. In the two-factor exploratory solution, the correlation between factor loading and item keying (true vs. false items) was over .9 in absolute value (Table SM-E1.1).

The confirmatory analysis results are presented in Table 4. A single general factor fit poorly (CFI = .649). The two-factor keying model fit well and split the items perfectly by direction, with loadings of .57–.78 on the *Accurate item* factor and .76–.83 on the *Inaccurate item* factor (Table SM-E1.2). The correlation between the factors was $r = .21$. The three-factor domain model converged but was inadmissible due to a non-positive-definite latent covariance matrix. Adding a method factor for the accurate-keyed items to the domain model did not help, as that model was also inadmissible.

**Table 4. Confirmatory model comparison (WLSMV, N = 4,992)**

| Model | Admissible | CFI | TLI | RMSEA [90% CI] | SRMR |
|---|---|---|---|---|---|
| 1-factor: general knowledge | yes | .649 | .571 | .168 [.165, .171] | .204 |
| 2-factor: keying (Accurate / Inaccurate) | yes | .947 | .934 | .066 [.063, .069] | .075 |
| 3-factor: domains (Capability / Mechanism / Consequences) | no | .661 | .562 | .170 [.167, .173] | .204 |
| 4-factor: 3 domains + accurate-item method factor | no | .979 | .969 | .045 [.042, .049] | .041 |

*Note: “Admissible = no” indicates a converged solution with a non-positive-definite latent covariance matrix.*

Figure 1 shows the correlation structure without any modeling at all, with the 12 items split into groups by both domain and keying. The cells correlated at .4 to .6 when they shared a keying direction but not the same knowledge domain. They correlated 0 to .2 when they shared a content domain but not a keying direction. The average same-keying correlation was .5, against an average same-domain correlation of .1.

## Robustness tests

To examine how robust these results are, we reproduced the structural tests above in a different sample from a survey of New Jersey residents (N = 1,561 complete responses). Results were very similar: reliability alpha was .76, two-factor CFI = .948 (RMSEA = .061), and an inadmissible three-factor domain model (Table SM-E2.1). We also repeated the main analyses with post-stratification weights adjusting to national benchmarks. The results did not materially change: item difficulties moved by at most .007, reliability and the confirmatory results were essentially unchanged, and every knowledge coefficient in the correlate and cross-domain models kept its sign and significance (Tables SM-E2.1 and SM-E2.2).

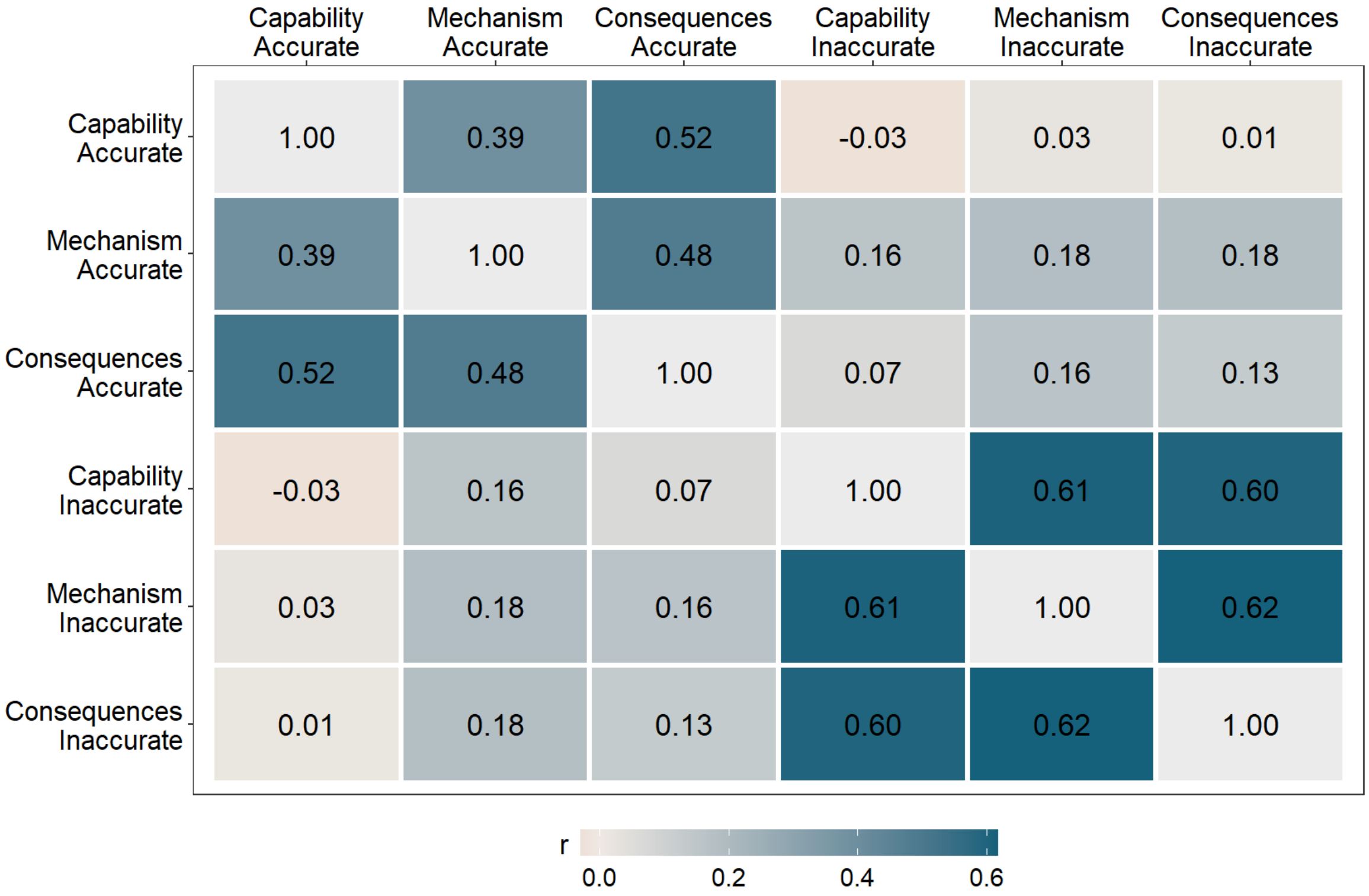

*Figure 1. Correlations among the six domain-by-keying subscale cells (two items each).*

# Explaining the scale dimensions

The identified two-factor structure deserves careful examination and explanation. Here, we present several possible accounts of this structure, along with tests that support or invalidate those explanations.

**1. Item wording.** Do the dimensions reflect sentence form rather than content, with false statements harder to process than true ones? The battery was written specifically to prevent this possibility. Every statement was phrased affirmatively; none of the statements contained negative wording like “AI does not” or “AI cannot”. The two dimensions thus do not stem from a contrast between plain and negated sentences, which is one typical source of wording-driven keying effects.

A related concern is that false statements might make stronger claims than the true ones. Leave-one-out analyses suggest that no individual statement is responsible for the second dimension. When any single statement was removed, the two-factor keying model still fit far better than a single factor (CFI = .94–.98, compared to .62–.72; Table SM-E3.1).

**2. Item difficulty**. Do true and false items form separate clusters because the former are easier than the latter? This does not seem to be the case either: the factor analysis models estimate item thresholds separately from the loadings. Tetrachoric correlations are estimated conditional on difficulty, meaning that a difference in item difficulty cannot by itself produce a factor. Moreover, the two keying groups overlapped in difficulty, and difficulty alone could not predict which factor an item loaded on. Two items within .02 of each other in difficulty loaded on opposite factors, while two items .15 apart loaded together.

**3. Careless responding.** Could inattentive respondents produce this structure mechanically, by defaulting to one answer across the battery (Schmitt & Stuits, 1985)? Careless responding was present in the sample, but did not explain the dimensions. The knowledge battery included an attention check item that instructed respondents to select “Not sure”, and 13% of respondents failed to do so (Table SM-E3.2). Those who ignored the instruction and picked a side anyway chose “Accurate” over “Inaccurate” 58% to 42%. The reliability alpha computed among people who failed the attention check only was -.07, compared to .79 among those who passed.

Moreover, with inattentive respondents removed, the two-dimension confirmatory model retained its good fit (CFI = .94), while the one-dimension model still fit poorly (CFI = .76) and the domain model remained inadmissible. The correlation between the keying factors rose from .2 to .4, which suggests that careless affirmation can suppress the association between dimensions. Even among careful respondents, however, the two dispositions remained far from one dimension. Excluding the respondents who failed the check did not substantively change any of the validity tests reported further in the paper, with results changing by at most .06.

**4. Acquiescence.** Are the dimensions due to a content-free response style -- a tendency among some respondents to endorse any statement, whatever its subject? Partly true, but not sufficient to explain the dimension structure. Within the AI battery, the rate of calling true statements “Accurate” and the rate of calling false statements “Accurate” correlated at .36 across respondents. People who endorsed more true statements also endorsed more false ones, suggesting that there was an affirmation tendency layered on top of knowledge. To test its magnitude, we also examined the tendency of people to say “Accurate” when presented with health/science statements unrelated to AI. Across the two domains, the overall “Accurate” rates correlated at .42. Affirmation is therefore a real disposition rather than noise, but it cannot be explained by content-free acquiescence alone.

**5. Uncertainty.** Could differences in willingness to answer produce the two dimensions? This could happen if either true or false statements were more likely to elicit “Not sure” responses. That was not what the data showed here. “Not sure” rates for true and false statements were nearly identical (.26 against .28) and correlated at .80 across respondents. A two-stage robustness test that separated giving a definite answer from the accuracy of those answers also confirmed this (Table SM-E3.3). Willingness to answer formed a single factor, and the definite answers still formed a two-factor structure based on keying direction. Uncertainty was partially a response style: its rate for AI statements correlated at .53 with that for the health and science claims. The style was more common among women ($r = .19$) and older respondents (.13), and less common among the educated (−.22) and those interested in AI (−.30). Because “Not sure” is scored as incorrect, part of any demographic difference in the scale scores reflects a willingness to guess.

**6. Attitude expression.** Does affirming a claim about AI reflect enthusiasm for the technology rather than knowledge? That could happen if accurate-keyed items said positive things about AI, while inaccurate-keyed ones criticized it. This was not the case here, however: item keying was separated from valence. Five of the six true statements are neutral or critical of AI rather than flattering, and none of the false statements criticizes it. We could also examine directly if people were deciding whether to endorse a statement based on their feelings about AI rather than knowledge. People reporting higher confidence in AI should have been less likely to endorse these five statements. Instead, the opposite was true: the average correlation of AI confidence with endorsing one of these five statements was small and positive ($r = .11$). The one flattering true statement, k2 (“AI can be used to help diagnose diseases”), correlated .32 with confidence in AI, and dropping it lowered the AIKI-True coefficients for trust, approval, reliance, and excitement by only .04 to .06.

**7. Two substantive dimensions: familiarity and verification.** None of the accounts above explain the structure on its own. Some can inflate the observed pattern, but none produces two weakly correlated factors. What remains then is the substantive account, under which the two dimensions could represent genuinely different cognitive acts. True claims about AI may feel familiar and be recognized from ambient information exposure. Rejecting a false claim means disagreeing with a plausible-sounding statement, which requires epistemic vigilance in addition to just recall. The two should therefore have different predictors and outcomes – and they do. As shown below, interest in AI is positively related to the Accurate-keyed score and negatively to the Inaccurate-keyed one. This is what we would expect if interest in AI information results in familiarity but cannot replace verification habits. Education is associated with higher scores on both, but it favored the verification side more than twice as strongly. We further examine the nature of these two dimensions in the following sections.

# Scale validity and related constructs

## Differential predictors: AI interest and analytical thinking

If the AIKI-True and AIKI-False subscales do indeed represent two distinct cognitive dimensions, we might expect that they would have different relationships with key predictors. For instance, being interested in AI may be more closely linked to *familiarity* (AIKI-True), while analytical thinking might be a better predictor of *verification* (AIKI-False). We examine these patterns with ordinary least squares regressions predicting the proportion of correct answers in each subscale (Figure 2, full results in Table SM-E4.1).

Controlling for demographic and political factors, interest in AI was positively associated with the AIKI-True score ($\beta = .25$, $p < .001$). At the same time, AI interest was negatively associated with the AIKI-False score ($\beta = -.16$, $p < .001$). Frequency of AI use was less predictive but showed a similar split, with a positive AIKI-True coefficient ($\beta = .06$, $p < .001$) and a negative AIKI-False one ($\beta = -.11$, $p < .001$). Figure SM-E4.2 shows mean scores by level of interest.

In the model examining the total AIKI-12 scale, the opposite coefficients of the two subscales largely cancel out. Interest showed only a small positive association with correct responses ($\beta = .05$, $p = .011$), and frequency of use was not significant ($\beta = -.04$, $p = .09$).

Education and cognitive reflection were linked to higher scores on both subscales, and both more strongly predicted verification (i.e., scoring well on AIKI-False; see the note to Table SM-E4.1 for difference tests). Having a college degree made a larger difference for verification ($\beta = .22$, $p < .001$) than for familiarity ($\beta = .10$, $p = .003$). Respondents who answered the reflection item correctly scored higher on both verification ($\beta = .30$, $p < .001$) and familiarity ($\beta = .23$, $p < .001$). Cognitive reflection was also the strongest single predictor of the total score ($\beta = .35$, $p < .001$).

There was a small but statistically significant difference in the relationship of the two subscales with analytical thinking, measured through a cognitive reflection item. Cognitive reflection correlated at .18 with the AIKI-False score and .14 with the AIKI-True score (Williams’s $t = -2.33$, $p = .02$). This difference was not explained by item difficulty: harder items were not meaningfully more strongly related to reflection than easier ones ($r = -.11$ across the 12 items).

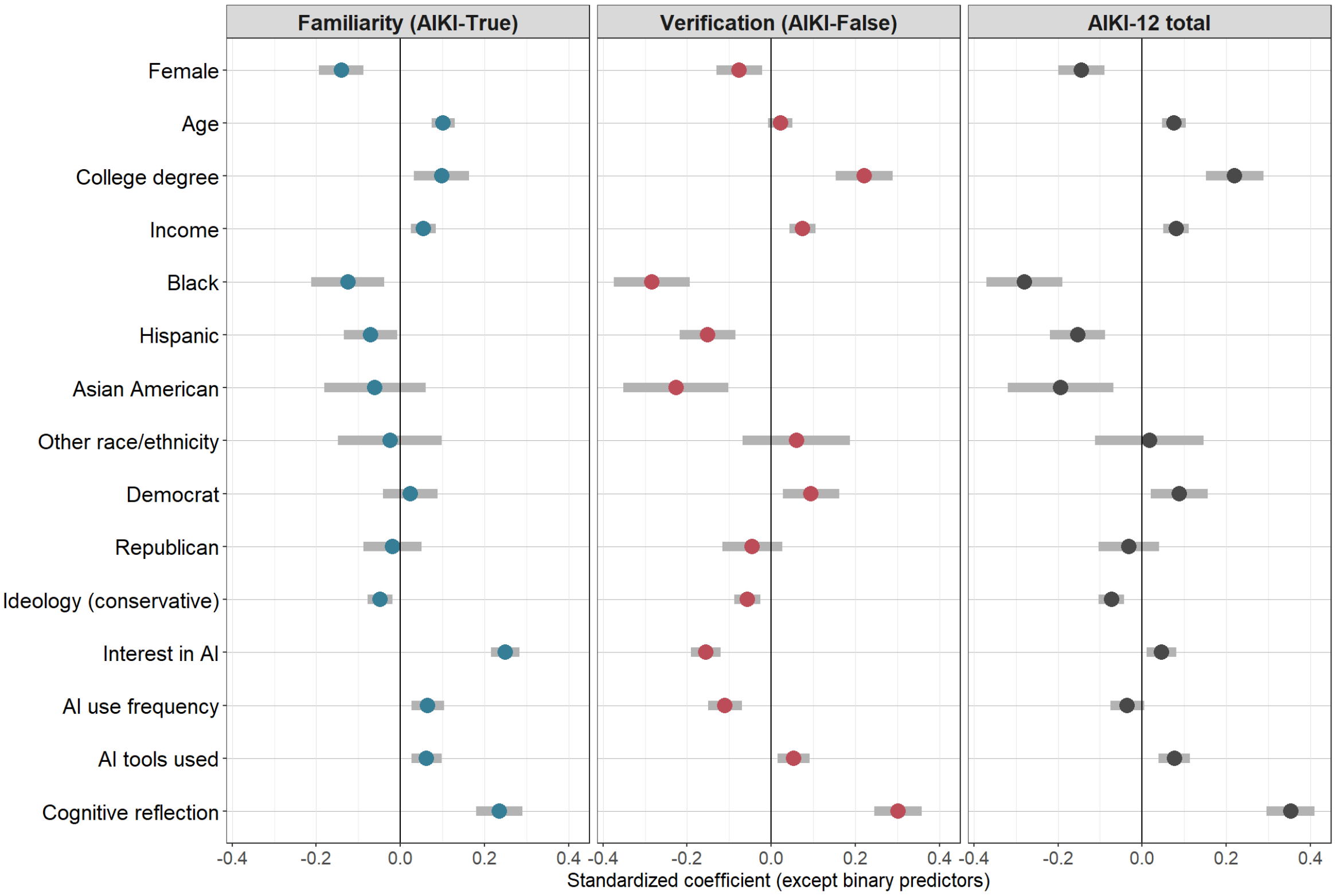

*Figure 2. Predictors of the proportion of correct answers on the two knowledge subscales and the AIKI-12 total. Standardized OLS coefficients (binary predictors as 0/1) with 95% CIs. $R^2 = .17$, .11, and .12.*

Examining signal detection indices provides further insight into the role of predictors for each subscale (details in Table SM-E4.3). Answering the cognitive reflection item correctly was associated with markedly higher sensitivity ($d'$ higher by 0.54, $p < .001$) without a significant change in response bias. This indicates analytical thinking is linked to a better ability to tell true from false AI statements, but not to a propensity to acquiesce or reject indiscriminately.

AI interest showed the opposite pattern. Higher interest was linked to more acquiescence ($c$ lower by 0.28 per scale point, $p < .001$) and somewhat lower ability to differentiate true and false claims ($d'$ lower by 0.09 per scale point, $p < .001$).

We thus see that interest is associated with a willingness to accept claims about AI, which translates into a higher *familiarity* score and lower *verification* score. Cognitive reflection is linked to being better at telling true claims from false, which increases scores for both subscales.

Interestingly, self-rated AI understanding correlated only $r = .14$ with AIKI-12, a notable divergence between perceived and actual knowledge. A self-report knowledge item is clearly no substitute for a measured one, since it largely tracks engagement and enthusiasm.

## Cross-domain patterns: Health and science knowledge

If recognizing true AI statements (AIKI-True) reflects a broader propensity to agree with plausible claims, this tendency may carry over to unrelated domains. We did indeed see this pattern when examining respondent answers about health and science claims which had the same response options of “Accurate”, “Inaccurate”, or “Not sure”. In models controlling for demographics, party, ideology, and conspiracy thinking ($N = 4,958$, $R^2 = .19$), higher AIKI-True scores predicted more agreement with false health and science claims ($\beta = .19$, $p < .001$). Verification carried over as well, but more weakly: higher AIKI-False scores predicted lower acceptance of the wrong health claims ($\beta = -.11$, $p < .001$) and more rejection of the true ones ($\beta = .12$, $p < .001$; Table SM-E5.1). These findings suggest that both individual tendency to agree and epistemic vigilance may be operating across domains.

We also examined whether the tendency to acquiesce (saying any statement is true regardless of veracity) could explain the two-factor structure of AIKI-12. To measure that tendency separately from AI knowledge, we used how often respondents answered “Accurate” to the health and science claims. Partialing this rate out of every AIKI-12 item left the fit of the two-factor confirmatory analysis unchanged (CFI = .947, RMSEA = .065), and the correlation between the two factors only moved from .21 to .22. The one-factor model still fit poorly (CFI = .69), and the domain model remained inadmissible.

## Correlates and outcomes: Trust, approval, and concern

In this section, we examine several variables that can be reasonably expected to have a relationship with AI knowledge. Table 5 compares the variance in those constructs explained by the total AIKI-12 score and its two subscales.

**Table 5. Variance explained by the AIKI-12 total and its subscales**

| Criterion | AIKI-12 total | AIKI-True alone | AIKI-False alone | Both subscales |
| --- | --- | --- | --- | --- |
| Confidence in AI | .007 | .047 | .102 | .173 |
| Generalized machine trust (1–10) | .007 | .027 | .072 | .113 |

| Criterion | AIKI-12 total | AIKI-True alone | AIKI-False alone | Both subscales |
| --- | --- | --- | --- | --- |
| Trust companies to use AI responsibly | .010 | .052 | .122 | .199 |
| Trust AI-written news | .007 | .056 | .111 | .193 |
| Approval of AI tasks | .022 | .050 | .177 | .260 |
| High-stakes reliance on AI | .002 | .071 | .091 | .188 |
| Excited about AI | .001 | .071 | .090 | .187 |
| Worried about AI | .049 | .017 | .040 | .051 |

*Note. $R^2$ in OLS models predicting the variable from AIKI scales only. Models with full controls are included in Table SM-E6.1.*

For every construct except “worry”, the AIKI-12 score explains considerably less variance compared to either subscale alone, with the combination of both subscales performing best of all. The main reason is that the two subscales often have opposite signs and can cancel each other out when combined. This pattern is visible on Figure 3 which shows standardized coefficients in regressions for each construct with the two subscales entered together as predictors. Every variable representing trust, reliance, approval, or enthusiasm was significantly positively linked to AIKI-True and significantly negatively linked to AIKI-False. The only construct positively associated with both subscales was being worried about AI. These results were substantively unchanged with demographics and cognitive reflection controlled: every coefficient kept its sign and significance, and none moved by more than .06 (see Table SM-E6.1).

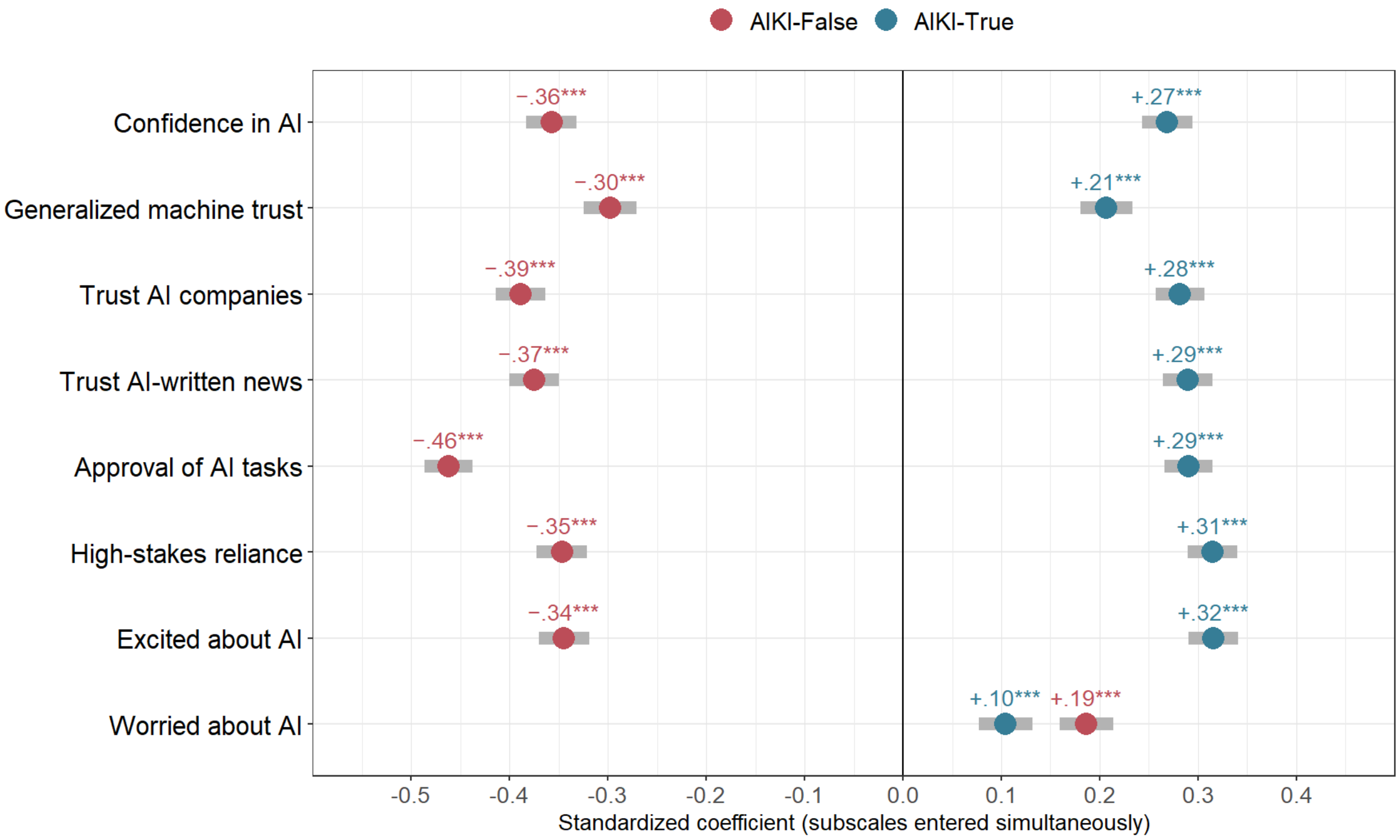

*Figure 3. Standardized coefficients (95% CIs) for the two knowledge subscales entered simultaneously.*
*** $p < .001$, $R^2 = .05–.26$. *Models adding control variables are presented in Table SM-E6.1.*

Item-level analyses suggest that no individual statement is driving the trust results (Table SM-E6.2): correctly rejecting each AIKI-False statement was associated with lower trust in AI ($r = −.23$ to $−.32$).

The pattern was also not based on the positive or negative tone of the statements with regard to AI. Rejecting a claim about the way in which AI processes information (k8) had the same correlation with trust as rejecting the claim that AI is objective and unbiased ($r = -.27$). Moreover, accepting true statements that did not flatter AI was still associated with higher trust ($r = .06$ to $.22$). Leave-one-out analysis removing each statement in turn left the subscale coefficients for trust largely unchanged. Approval and reliance showed the same pattern. A two-stage robustness analysis showed that the negative associations with AIKI-False reflect the accuracy of definite answers rather than willingness to answer (Table SM-E6.3). The weaker positive associations with AIKI-True reflected both.

Signal detection indices offer a more direct view of these associations (Table SM-E6.4). Entered together, sensitivity and response bias explained more variance than the two subscales for every construct except worry. Respondents who trusted, approved of, relied on, or felt excited about AI were more ready to call claims about AI accurate ($\beta = -.35$ to $-.48$). Controlling for bias, they were also less able to tell true claims from false ones ($\beta = -.21$ to $-.31$). Worry showed the opposite pattern: it was linked to higher ability to differentiate true and false answers ($\beta = .20$) and was unrelated to response bias.

## AI knowledge and AI trust

The relationship between knowledge and trust in AI is of particular theoretical and practical interest.

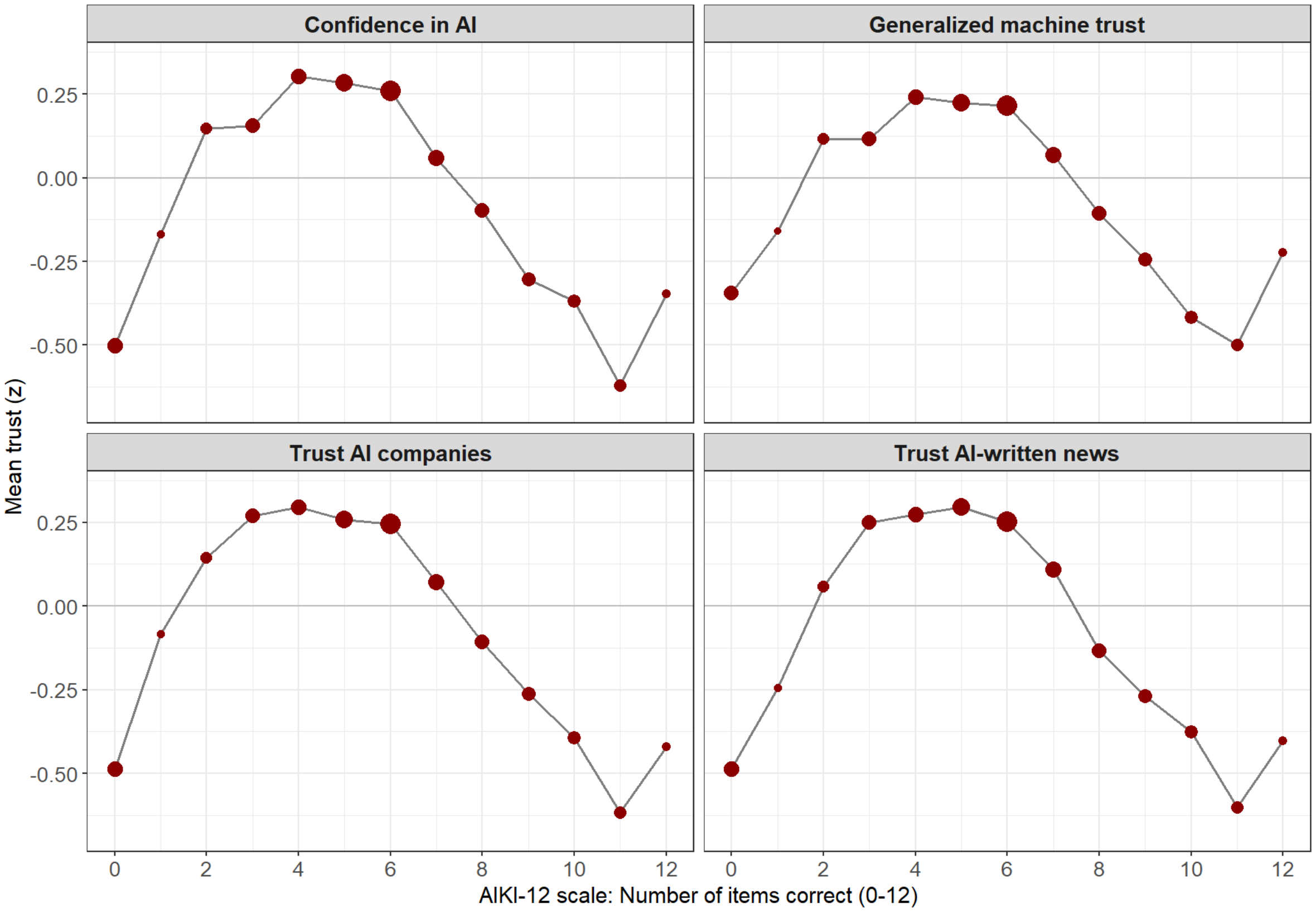

*Figure 4. Mean standardized trust by number of AIKI-12 items correct for each of the four trust variables. Point size scales with the number of respondents at each score. Figure SM-E7.2 repeats this figure with demographics controlled.*

For all four trust variables examined here, respondents who had very low or very high scores on the AIKI-12 knowledge scale were less trusting. It was people with mid-level AI knowledge who had the highest trust. In four models predicting standardized trust variables with linear and squared AI knowledge terms, the quadratic term was significant and negative ($b = -2.6$ to $-3.4$, all $p < .001$), producing an inverted U that peaked at a score of about 5 of 12 correct answers (see Figure 4 and Table SM-E7.1).

We could reasonably ask if this pattern stems from the two-factor structure of AI knowledge alone. Respondents who score low on AIKI-12 by definition need to have low scores on both subscales. Those who score high on AIKI-12 can only do it by scoring high on both subscales. However, it is possible to reach the middle of the scale by doing well on *familiarity* (AIKI-True) and relatively worse on *verification* (AIKI-False). Indeed, we find that 63% of respondents who got 4 to 6 knowledge items correct scored better on AIKI-True than AIKI-False. Since *familiarity* predicts higher trust, this pattern should result in more trusting respondents with mid-level knowledge scores.

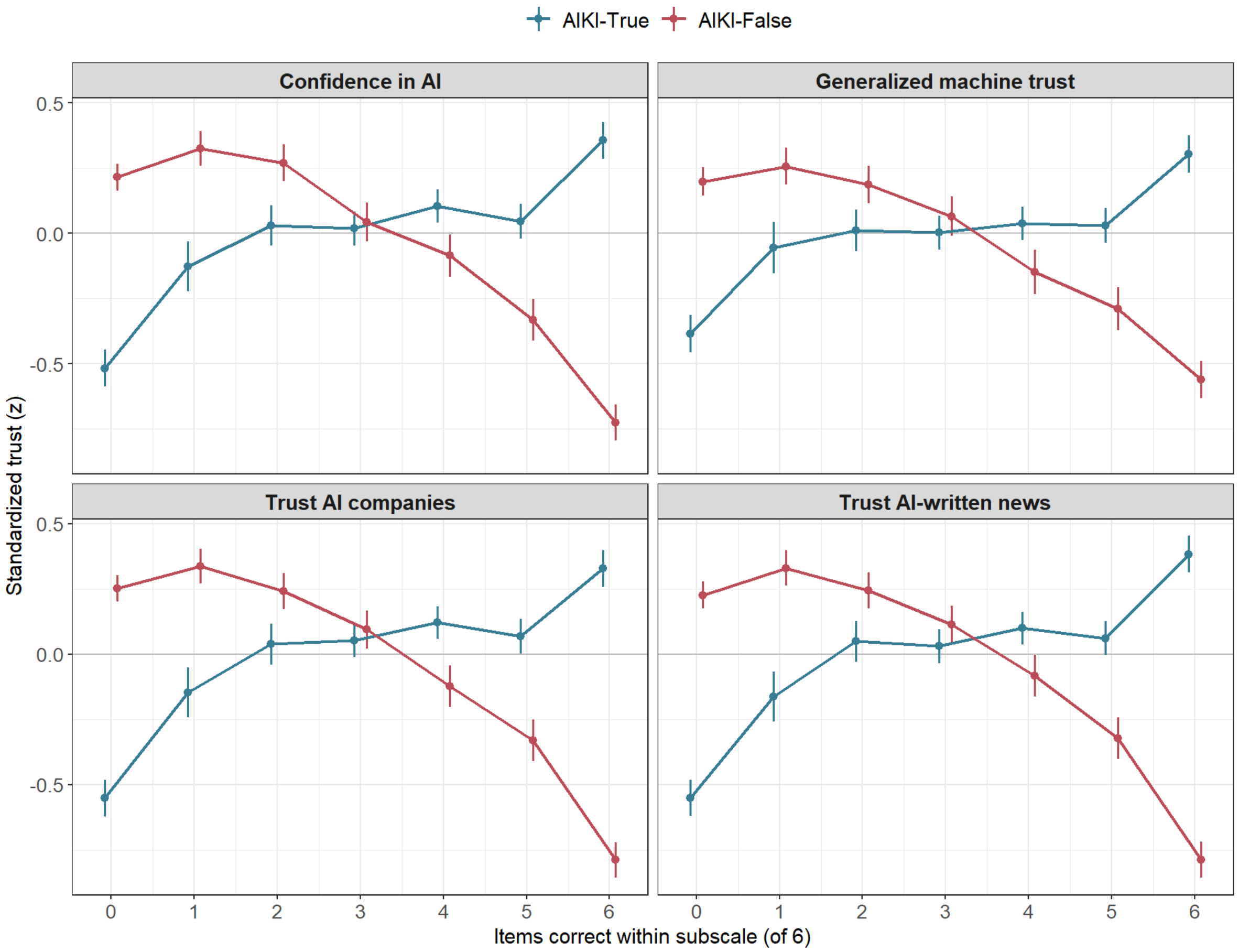

*Figure 5. Standardized trust (z) by number of items correct within each keying subscale, for each of the four single-item trust criteria, with 95% CIs. Blue: AIKI-True; red: AIKI-False. Figure SM-E7.3 repeats the figure with demographics controlled.*

Even though this explains part of the observed relation between trust and knowledge, our analyses reveal a more complicated pattern. Controlling for the linear effects of both subscales did reduce the quadratic term by 27–30% but did not eliminate it (see Table SM-E7.1). Additional models showed that most of the remaining curvilinear relationship came from AIKI-False: trust dropped more steeply the more of the false statements people rejected.

Interestingly, respondents answering all 12 items correctly ($n = 137$) had higher trust than those who had 11 correct responses ($n = 251$). One explanation is that the majority (65%) of people who gave 11 correct responses missed one of the true statements. This means they had a lower score on *familiarity* (AIKI-True), which is associated with lower trust.

Plotting trust variables against each knowledge subscale (Figure 5) shows more clearly where the total score inverted U curve comes from. The AIKI-False curve fell steeply after the first statement, while the AIKI-True curve rose more unevenly and was nearly flat in the middle of its range.

# Discussion

This study aimed to develop a short and accessible measure of AI knowledge for use in general-population surveys. The AIKI-12 meets the practical goals that motivated it. The full scale is 120 words long and reads at about a sixth-grade level. Furthermore, no item was near the floor or ceiling, the scale was reliable ($\alpha = .76$), and its structure was replicated in an independent sample. A more consequential finding, however, concerns what the scale reveals about the nature of AI knowledge.

## Two dimensions of AI knowledge

The three content domains that guided item writing did not emerge as separate scale dimensions. Items clustered by the direction of their correct answer rather than by their topic. Recognizing true statements about AI and rejecting false ones formed two separate weakly correlated factors ($r = .21$).

We examined several alternative explanations for this structure, including item wording, item difficulty, careless responding, acquiescence, uncertainty, and attitude expression. Some of these processes were present in the data, but none could account for the pattern on its own.

We interpret the two dimensions of the scale as *familiarity* and *verification*. Familiarity is linked to the recognition of true claims, which people may encounter through ambient exposure to information about AI. Verification, in contrast, reflects our ability to reject claims that sound plausible but are not true. In signal detection terms, familiarity is closely tied to our readiness to accept claims about AI ($r = -.81$ for response bias), while verification more closely tracks the ability to tell true claims from false ones ($r = .62$ for sensitivity). This interpretation is consistent with research showing that people may accept statements by default, while rejecting them requires further effort (Gilbert, 1991). It is also in line with evidence that familiarity alone can make claims seem true (Dechêne et al., 2010; Pennycook et al., 2018).

The predictors of the two subscales support this interpretation. Interest in AI and frequency of AI use were associated with higher familiarity, but lower verification scores. In signal detection terms, interest was linked mainly to a willingness to accept claims about AI, and to a somewhat lower ability to differentiate true and false claims. Cognitive reflection showed the opposite pattern. Respondents who answered the reflection item correctly were better at telling true claims from false, with no change in their propensity to agree indiscriminately. This mirrors evidence that analytical thinking helps people distinguish true from false news headlines (Pennycook & Rand, 2019).

## Implications for measuring AI knowledge

Our results have several key implications for researchers who study AI knowledge. First, keying balance is not just technically but substantively important. A scale containing mostly true statements will mainly measure familiarity, along with a tendency to agree. Thus, differences in keying could help explain why studies of AI literacy reach different conclusions about its association with attitudes toward AI.

The AIKI-12 total score should also be used with care. The total is a reliable summary of overall accuracy. It is appropriate for describing what the public knows about AI, tracking change over time, or comparing groups. When the goal is to examine how AI knowledge relates to other constructs, we recommend reporting the AIKI-True and AIKI-False subscales separately.

Subscale use can make a substantive difference. For trust, approval, reliance, and excitement, the total AIKI-12 score explained at most about 2% of the variance. The two subscales together explained 11% to 26%. If we examine the total score alone, we could conclude that AI knowledge is nearly unrelated to these variables. The subscales show that it is related to them, in opposite directions.

The “Not sure” option of the scale also deserves attention. Uncertainty is partially a response style, more common among women and older respondents. Scoring it as incorrect contributes to group differences in knowledge scores, as research on political knowledge has also found (Mondak & Anderson, 2004). Scholars who are comparing groups may wish to examine “Not sure” rates alongside the scale scores.

Finally, self-reports are no substitute for objective measures. Self-reported AI understanding correlated with the AIKI-12 scale only at .14. This divergence between perceived and actual knowledge is consistent with recent evidence on differences between self-reported and objective AI literacy (Zhang et al., 2026).

## AI knowledge and attitudes

AI knowledge had a complex relationship with AI trust. Respondents with mid-level knowledge scores were the most trusting, while those with very low or very high scores trusted AI less. Part of this inverted U pattern reflected the composition of the total score. Most of the rest was due to the *verification* dimension, with trust declining more steeply as respondents rejected more of the false statements.

With both dimensions considered together, people who recognized true claims about AI tended to trust and approve of it more. Those who rejected false claims tended to trust it less. Signal detection indices sharpen this pattern: people who trusted AI more were more ready to accept claims about it, and less able to tell true claims from false ones. Worry about AI was the exception, positively associated with both the *familiarity* and *verification* subscales.

Overall, the results suggest that exposure to information about AI may not be enough to build the kind of knowledge that helps people evaluate it fully and critically. Interest in AI and frequency of AI use, both likely to increase exposure to AI-related content, were associated with higher familiarity but lower verification. AI literacy efforts may thus need to go beyond describing what AI can do and focus on its limits, highlighting the hyperbolic claims that circulate in public discourse.

## Limitations and future research

We note several limitations. First, our sample relies on an online non-probability survey. We used demographic quotas and post-stratification weights, and weighting did not change our results. Still, population estimates should be interpreted with caution. Importantly, we also only tested the scale in a specific national context and have not confirmed its performance outside the United States.

While the AIKI-12 scale covers general principles and not specific features, we acknowledge that the fast-paced changes in technology can quickly make specific statements about it outdated. The correct answers on the scale reflect current literature and may need to be revised over time.

Future research should validate this scale outside the U.S. AIKI-12 can be used to track how public knowledge of AI changes over time. Further studies should also examine whether the *familiarity* and *verification* dimensions have different relations to news exposure, technology use patterns, and literacy interventions.

**AI disclosure**: Claude Code (Anthropic, Claude Opus 5.5, high-effort mode) was used to assist with literature searches, exploring analytical options, R code development and checking, proofreading, and organizing supplementary materials. The authors reviewed model output but made all research decisions independently. They are fully responsible for all analytical choices, results, and conclusions.

**Data and code availability**: The data and code required to fully replicate this study are available on Zenodo at https://doi.org/10.5281/zenodo.25680193. The AIKI-12 scale, its manual, Qualtrics import files, and scoring functions in R and Python are available at https://doi.org/10.5281/zenodo.25680722.

# References

Alba, J. W., & Hutchinson, J. W. (2000). Knowledge calibration: What consumers know and what they think they know. *Journal of Consumer Research*, *27*(2), 123–156. https://doi.org/10.1086/314317

Batailler, C., Brannon, S. M., Teas, P. E., & Gawronski, B. (2022). A Signal Detection Approach to Understanding the Identification of Fake News. *Perspectives on Psychological Science*, *17*(1), 78–98. https://doi.org/10.1177/1745691620986135

Bentler, P. M., & Bonett, D. G. (1980). Significance tests and goodness of fit in the analysis of covariance structures. *Psychological Bulletin*, *88*(3), 588–606. https://doi.org/10.1037/0033-2909.88.3.588

Billiet, J. B., & McClendon, M. J. (2000). Modeling acquiescence in measurement models for two balanced sets of items. *Structural Equation Modeling: A Multidisciplinary Journal*, *7*(4), 608–628. https://doi.org/10.1207/S15328007SEM0704_5

Browne, M. W., & Cudeck, R. (1993). Alternative ways of assessing model fit. In K. A. Bollen & J. S. Long (Eds.), *Testing Structural Equation Models* (pp. 136–162). Sage.

Brucks, M. (1985). The effects of product class knowledge on information search behavior. *Journal of Consumer Research*, *12*(1), 1–16. https://doi.org/10.1086/209031

Carlson, J. P., Vincent, L. H., Hardesty, D. M., & Bearden, W. O. (2009). Objective and subjective knowledge relationships: A quantitative analysis of consumer research findings. *Journal of Consumer Research*, *35*(5), 864–876. https://doi.org/10.1086/593688

Carolus, A., Koch, M. J., Straka, S., Latoschik, M. E., & Wienrich, C. (2023). MAILS – Meta AI literacy scale: Development and testing of an AI literacy questionnaire based on well-founded competency models and psychological change- and meta-competencies. *Computers in Human Behavior: Artificial Humans*, *1*(2), 100014. https://doi.org/10.1016/j.chbah.2023.100014

Cronbach, L. J. (1942). Studies of acquiescence as a factor in the true-false test. *Journal of Educational Psychology*, *33*(6), 401–415. https://doi.org/10.1037/h0054677

Cronbach, L. J. (1946). Response sets and test validity. *Educational and Psychological Measurement*, *6*(4), 475–494. https://doi.org/10.1177/001316444600600405

Dechêne, A., Stahl, C., Hansen, J., & Wänke, M. (2010). The truth about the truth: A meta-analytic review of the truth effect. *Personality and Social Psychology Review*, *14*(2), 238–257. https://doi.org/10.1177/1088868309352251

Ellen, P. S. (1994). Do we know what we need to know? Objective and subjective knowledge effects on pro-ecological behaviors. *Journal of Business Research*, *30*(1), 43–52. https://doi.org/10.1016/0148-2963(94)90067-1

Fazio, L. K., Brashier, N. M., Payne, B. K., & Marsh, E. J. (2015). Knowledge does not protect against illusory truth. *Journal of Experimental Psychology: General*, *144*(5), 993–1002. https://doi.org/10.1037/xge0000098

Frederick, S. (2005). Cognitive reflection and decision making. *Journal of Economic Perspectives*, *19*(4), 25–42. https://doi.org/10.1257/089533005775196732

Galesic, M., & Bosnjak, M. (2009). Effects of Questionnaire Length on Participation and Indicators of Response Quality in a Web Survey. *Public Opinion Quarterly*, *73*(2), 349–360. https://doi.org/10.1093/poq/nfp031

Gilbert, D. T. (1991). How mental systems believe. *American Psychologist*, *46*(2), 107–119. https://doi.org/10.1037/0003-066X.46.2.107

Gilbert, D. T., Tafarodi, R. W., & Malone, P. S. (1993). You can’t not believe everything you read. *Journal of Personality and Social Psychology*, *65*(2), 221–233. https://doi.org/10.1037/0022-3514.65.2.221

Green, D. M., & Swets, J. A. (1966). *Signal detection theory and psychophysics*. Wiley.

Hasher, L., Goldstein, D., & Toppino, T. (1977). Frequency and the conference of referential validity. *Journal of Verbal Learning and Verbal Behavior*, *16*(1), 107–112. https://doi.org/10.1016/S0022-5371(77)80012-1

Herzog, A. R., & Bachman, J. G. (1981). Effects of questionnaire length on response quality. *Public Opinion Quarterly*, *45*(4), 549–559. https://doi.org/10.1086/268687

Hornberger, M., Bewersdorff, A., & Nerdel, C. (2023). What do university students know about artificial intelligence? Development and validation of an AI literacy test. *Computers and Education: Artificial Intelligence*, *5*, 100165. https://doi.org/10.1016/j.caeai.2023.100165

Hu, L., & Bentler, P. M. (1999). Cutoff criteria for fit indexes in covariance structure analysis: Conventional criteria versus new alternatives. *Structural Equation Modeling: A Multidisciplinary Journal*, *6*(1), 1–55. https://doi.org/10.1080/10705519909540118

Jeong, D., Aggarwal, S., Robinson, J., Kumar, N., Spearot, A., & Park, D. S. (2023). Exhaustive or exhausting? Evidence on respondent fatigue in long surveys. *Journal of Development Economics*, *161*, 102992. https://doi.org/10.1016/j.jdeveco.2022.102992

Krosnick, J. A. (1999). Survey research. *Annual Review of Psychology*, *50*(1), 537–567. https://doi.org/10.1146/annurev.psych.50.1.537

Kruger, J., & Dunning, D. (1999). Unskilled and unaware of it: How difficulties in recognizing one’s own incompetence lead to inflated self-assessments. *Journal of Personality and Social Psychology*, *77*(6), 1121–1134. https://doi.org/10.1037/0022-3514.77.6.1121

Laupichler, M. C., Aster, A., Haverkamp, N., & Raupach, T. (2023). Development of the “Scale for the assessment of non-experts’ AI literacy” – An exploratory factor analysis. *Computers in Human Behavior Reports*, *12*, 100338. https://doi.org/10.1016/j.chbr.2023.100338

Lee, S., Diehl, T., & Valenzuela, S. (2022). Rethinking the Virtuous Circle Hypothesis on Social Media: Subjective versus Objective Knowledge and Political Participation. *Human Communication Research*, *48*(1), 57–87. https://doi.org/10.1093/hcr/hqab014

Long, D., & Magerko, B. (2020). What is AI literacy? Competencies and design considerations. *Proceedings of the 2020 CHI Conference on Human Factors in Computing Systems*, 1–16. https://doi.org/10.1145/3313831.3376727

Lumley, T. (2004). Analysis of complex survey samples. *Journal of Statistical Software*, *9*(8), 1–19. https://doi.org/10.18637/jss.v009.i08

Markus, A., Carolus, A., & Wienrich, C. (2025). Objective measurement of AI literacy: Development and validation of the AI competency objective scale (AICOS). *Computers and Education: Artificial Intelligence*, *9*, 100485. https://doi.org/10.1016/j.caeai.2025.100485

Markus, A., Carolus, A., & Wienrich, C. (2026). How to measure AI literacy (fast): Development and norming of the AI competence objective scale short version (AICOS-S). *Computers in Human Behavior: Artificial Humans*, *8*, 100298. https://doi.org/10.1016/j.chbah.2026.100298

Mondak, J. J., & Anderson, M. R. (2004). The knowledge gap: A reexamination of gender-based differences in political knowledge. *The Journal of Politics*, *66*(2), 492–512. https://doi.org/10.1111/j.1468-2508.2004.00161.x

Ng, D. T. K., Leung, J. K. L., Chu, S. K. W., & Qiao, M. S. (2021). Conceptualizing AI literacy: An exploratory review. *Computers and Education: Artificial Intelligence*, *2*, 100041. https://doi.org/10.1016/j.caeai.2021.100041

Park, C. W., Mothersbaugh, D. L., & Feick, L. (1994). Consumer knowledge assessment. *Journal of Consumer Research*, *21*(1), 71–82. https://doi.org/10.1086/209383

Paulhus, D. L. (1991). Measurement and control of response bias. In J. P. Robinson, P. R. Shaver, & L. S. Wrightsman (Eds.), *Measures of personality and social psychological attitudes* (pp. 17–59). Academic Press.

Pennycook, G., Cannon, T. D., & Rand, D. G. (2018). Prior exposure increases perceived accuracy of fake news. *Journal of Experimental Psychology: General*, *147*(12), 1865–1880. https://doi.org/10.1037/xge0000465

Pennycook, G., & Rand, D. G. (2019). Lazy, not biased: Susceptibility to partisan fake news is better explained by lack of reasoning than by motivated reasoning. *Cognition*, *188*, 39–50. https://doi.org/10.1016/j.cognition.2018.06.011

Raju, P. S., Lonial, S. C., & Mangold, W. G. (1995). Differential effects of subjective knowledge, objective knowledge, and usage experience on decision making: An exploratory investigation. *Journal of Consumer Psychology*, *4*(2), 153–180. https://doi.org/10.1207/s15327663jcp0402_04

Revelle, W. (2024). *psych: Procedures for psychological, psychometric, and personality research* [Computer software]. Northwestern University.

Rosseel, Y. (2012). lavaan: An R package for structural equation modeling. *Journal of Statistical Software*, *48*(2), 1–36. https://doi.org/10.18637/jss.v048.i02

Schmitt, N., & Stuits, D. M. (1985). Factors defined by negatively keyed items: The result of careless respondents? *Applied Psychological Measurement*, *9*(4), 367–373. https://doi.org/10.1177/014662168500900405

Selnes, F., & Grønhaug, K. (1986). Subjective and objective measures of product knowledge contrasted. *Advances in Consumer Research, 13*, 67–71.

Soto-Sanfiel, M. T., Angulo-Brunet, A., & Lutz, C. (2025). The scale of artificial intelligence literacy for all (SAIL4ALL): Assessing knowledge of artificial intelligence in all adult populations. *Humanities and Social Sciences Communications*, *12*(1), 1618. https://doi.org/10.1057/s41599-025-05978-3

Sperber, D., Clément, F., Heintz, C., Mascaro, O., Mercier, H., Origgi, G., & Wilson, D. (2010). Epistemic vigilance. *Mind & Language*, *25*(4), 359–393. https://doi.org/10.1111/j.1468-0017.2010.01394.x

Thalmayer, A. G., Saucier, G., & Eigenhuis, A. (2011). Comparative validity of brief to medium-length Big Five and Big Six personality questionnaires. *Psychological Assessment*, *23*(4), 995–1009. https://doi.org/10.1037/a0024165

Thomson, K. S., & Oppenheimer, D. M. (2016). Investigating an alternate form of the cognitive reflection test. *Judgment and Decision Making*, *11*(1), 99–113.

Wang, B., Rau, P.-L. P., & Yuan, T. (2023). Measuring user competence in using artificial intelligence: Validity and reliability of artificial intelligence literacy scale. *Behaviour & Information Technology*, *42*(9), 1324–1337. https://doi.org/10.1080/0144929X.2022.2072768

Zhang, S., Xiao, R., Botelho, A. F., Liao, G., Chiu, T. K. F., Stamper, J., & Koedinger, K. R. (2026). How to assess AI literacy: Misalignment between self-reported and objective-based measures. *Proceedings of the 16th International Learning Analytics and Knowledge Conference*, 405–414. https://doi.org/10.1145/3785022.3785088

# Supplementary Materials

**Familiarity is not verification: Validating a balanced AI knowledge scale (AIKI-12)**

## A. Sample composition

Table SM-A.1 shows the composition of the national sample, unweighted and weighted. Weighted analyses use the post-stratification weights described in the Method section, with design-based standard errors.

**Table SM-A.1. Composition of the national sample (N = 5,154)**

| | n | % | % weighted |
|---|---|---|---|
| Gender | | | |
| Women | 2,590 | 50.3 | 50.8 |
| Men | 2,564 | 49.7 | 49.2 |
| Age | | | |
| 18–29 | 1,311 | 25.4 | 19.9 |
| 30–44 | 1,222 | 23.7 | 26.3 |
| 45–59 | 1,054 | 20.5 | 24.8 |
| 60 and older | 1,567 | 30.4 | 29.0 |
| Education | | | |
| High school or less | 2,047 | 39.7 | 38.5 |
| Some college or associate degree | 1,656 | 32.1 | 30.1 |
| Bachelor’s degree | 884 | 17.2 | 19.6 |
| Postgraduate | 567 | 11.0 | 11.7 |
| Household income | | | |
| Under $25,000 | 1,575 | 30.6 | 29.3 |
| $25,000 to under $50,000 | 1,340 | 26.0 | 25.5 |
| $50,000 to under $75,000 | 897 | 17.4 | 18.3 |
| $75,000 to under $100,000 | 512 | 9.9 | 11.1 |
| $100,000 and over | 830 | 16.1 | 15.8 |
| Race and ethnicity | | | |
| White | 2,833 | 55.0 | 59.8 |
| Black | 564 | 10.9 | 10.6 |
| Hispanic | 1,263 | 24.5 | 20.0 |
| Asian American | 256 | 5.0 | 6.4 |
| Other | 238 | 4.6 | 3.2 |

| | n | % | % weighted |
| --- | --- | --- | --- |
| Party identification | | | |
| Democrat | 1,904 | 37.0 | 37.4 |
| Republican | 1,636 | 31.8 | 32.9 |
| Independent or other | 1,607 | 31.2 | 29.7 |
| Ideology | | | |
| Liberal | 1,584 | 30.8 | 29.6 |
| Moderate | 1,893 | 36.8 | 36.8 |
| Conservative | 1,672 | 32.5 | 33.6 |

*Note. Mean age 46.5 (SD = 19.1), range 18–99. Percentages are based on respondents who answered each item and may not total 100 because of rounding.*

# B. Instrument development

## B1. Pretest and item selection

The pretest included 32 candidate statements, 5-6 true and 5-6 false ones for each of the 3 thematic domains. All statements were phrased affirmatively, and false statements deliberately did not include negations.

Statements were shown in three matrices with randomized row order, each with an attention check. We excluded respondents who failed any check or finished the survey in under five minutes, leaving 526 total cases. We kept two items for each combination of domain and keying, based on difficulty (targeting .25–.70), corrected item-total correlations, moderate “Not sure” rates, and content coverage. One false capability item, about detecting AI-generated content, was later replaced with the moral judgment item (k4), because its content overlapped with a retained true item.

Items were slightly harder in the main survey compared to the pretest (mean difference in proportion correct −.05), especially the easiest true statements. The rank order of item difficulty was largely preserved (Spearman $\rho = .92$). This is consistent with differences in sample composition, since pretest respondents were younger and more engaged with AI.

## B2. Selected knowledge items

The correct answer for each scale statement is based on the literature at the time when the survey was fielded (July 2026).

**k1. AI content can be hard to distinguish from content produced by humans.** *True.* Research has found that people do not do much better than random chance when asked to identify AI text (Kreps et al., 2022) or images (Nightingale & Farid, 2022).

**k2. AI can be used to help diagnose diseases.** *True.* Helping with medical diagnosis is a well-established use of AI. For instance, AI tools have helped identify skin cancer in photos (Esteva et al., 2017) and radiology images (McKinney et al., 2020).

**k3. AI can reliably determine whether online information is true.** *False.* Reliable AI use for fact-checking remains an open research problem. AI tools do well on narrow tasks, but tend to perform worse on new claims that they have not been trained on (Guo et al., 2022). Language models can also produce plausible-sounding false statements.

**k4. AI can determine what is morally right or wrong.** *False.* What a model produces reflects its training data and the choices of its developers, not morality. Model answers to moral questions can also be unstable over time (Krügel et al., 2023), inconsistent in contested cases, and sensitive to question wording (Scherrer et al., 2023).

**k5. AI can give different answers to the same question at different times.** *True.* Language models generate text by sampling from a probability distribution over possible next words. This means that the same prompt can produce different outputs each time (Holtzman et al., 2020). Outputs can also change with small changes in prompt formatting (Sclar et al., 2024).

**k6. AI reasoning is often unclear even to the people who built it.** *True.* Modern AI systems can learn billions of parameters from data. We cannot directly evaluate how those parameters are producing a specific result. This has been investigated in research on interpretability (Lipton, 2018; Rudin, 2019). The explanations which models give for their own reasoning can also be incorrect (Turpin et al., 2023).

**k7. AI uses only information verified by experts.** *False.* Large language models are trained on text collected from the web, books, media stories, and other sources (Brown et al., 2020). The bulk of that information, especially web content, is not verified by experts.

**k8. AI sees words and images the same way as a human does.** *False.* Image classifiers rely on different cues than people do. Networks trained on ImageNet classify based on texture, while humans generally rely on shape (Geirhos et al., 2019). Language models process text as numerical tokens, often fragments of words, and learn statistical relationships among them. That processing is also different from how people read text.

**k9. AI can learn things from personal data that users did not mean to share.** *True.* Models have long been able to infer sensitive information from digital data. For instance, social media “Likes” can predict sexual orientation, political views, religion, and personality with substantial accuracy (Kosinski et al., 2013).

**k10. AI can influence decisions in hiring, lending, or policing.** *True.* AI systems are used in all three areas. Automated tools with limited validation are sold to employers (Raghavan et al., 2020). Machine-learning credit models are used in lending with fairness implications (Fuster et al., 2022). In criminal justice, such tools can generate offender risk scores (Angwin et al., 2016) and inform where officers would patrol (Lum & Isaac, 2016).

**k11. AI decisions are always reviewed by humans before they are used.** *False.* Many automated decisions take effect without individual human review. For instance, online platforms remove and downrank large volumes of content automatically (Gorwa et al., 2020). Even where human review is required, it is often limited. In a review of policies that mandate human oversight of government algorithms, Green (2022) found that people often could not perform the required oversight.

**k12. AI is objective and unbiased.** *False.* AI systems learn from human data and reproduce its biases. This is true for text associations (Caliskan et al., 2017), as well as for image classification (Buolamwini & Gebru, 2018). Beyond data, bias can emerge due to the way a system is designed or the way it is used.

## B3. Scale item readability

We conducted analyses comparing the text of the AIKI-12 with two recent measures of AI literacy:

1) The SAIL4ALL (Soto-Sanfiel et al., 2025): the 52 true/false statements listed in its published supplement

2) AICOS (Markus et al., 2025): the 51 multiple-choice items of the final scale, and the 12 items of its published short form, AICOS-S (Markus et al., 2026)

For the AICOS and AICOS-S, we scored each question along with its four answer options. Table SM-B3.1 reports standard readability scores and word frequency for each instrument. Every metric we used rated the AIKI-12 as the easiest of the item sets compared. Its consensus grade level was 6.0, compared to 12.0 for the SAIL4ALL, the AICOS, and the AICOS-S. Word frequency is the most reliable comparison for items this short, because it does not depend on sentence length. No word in the AIKI-12 was rarer than about one occurrence per million words, compared to 0.6% of the words in the SAIL4ALL, 2.0% in the AICOS, and 2.1% in the AICOS-S. The full AIKI-12 is 120 words long, against 634 words for the SAIL4ALL, 2,952 for the AICOS, and 668 for the 12-item AICOS-S.

Grade-level measures estimate the US school grade needed to read the text. A higher Flesch Reading Ease means easier text. Zipf is a log word-frequency scale, for which a score of 3 means about one occurrence per million words. FORCAST and word frequency are metrics that do not depend on sentence length.

**Table SM-B3.1. Readability of the AIKI-12 and two AI literacy instruments**

| Measure | AIKI-12 | SAIL4ALL | AICOS | AICOS-S |
| --- | --- | --- | --- | --- |
| Items | 12 | 52 | 51 | 12 |
| Words per item, mean | 10.0 | 12.2 | 57.9 | 55.7 |
| Longest item, words | 14 | 24 | 142 | 114 |
| Total words | 120 | 634 | 2,952 | 668 |
| Consensus grade level | 6.0 | 12.0 | 12.0 | 12.0 |
| Flesch Reading Ease | 63.4 | 41.0 | 44.4 | 43.9 |
| Flesch–Kincaid grade | 6.9 | 10.6 | 10.2 | 10.2 |

| Measure | AIKI-12 | SAIL4ALL | AICOS | AICOS-S |
| --- | --- | --- | --- | --- |
| Gunning Fog index | 10.3 | 13.3 | 12.8 | 12.9 |
| Coleman–Liau grade | 8.0 | 12.3 | 12.3 | 11.6 |
| FORCAST grade | 11.0 | 12.3 | 12.2 | 12.1 |
| Dale–Chall score | 11.0 | 12.2 | 11.6 | 11.8 |
| Median word frequency (Zipf) | 5.57 | 5.21 | 5.39 | 5.46 |
| Words rarer than Zipf 3 | 0.0% | 0.6% | 2.0% | 2.1% |

*Note. SAIL4ALL: the 52 items listed in its published supplement. AICOS: the 51 items of the final scale, each scored with its four answer options. AICOS-S: the 12 items of the published short form, scored the same way. Both use the English wording in the AICOS-S supplement, which lists all 51 AICOS items.*

# C. Survey items

This section includes the wording for survey items used in the analyses. Table SM-C.1 shows response distributions for the health and science claims.

**[AI Knowledge Inventory (AIKI-12)] Below are some statements about AI. To the best of your knowledge, how accurate is each of those statements?**
[*shown in random order, with an instructed row attention check included*]

- AI content can be hard to distinguish from content produced by humans
- AI can be used to help diagnose diseases
- AI can reliably determine whether online information is true
- AI can determine what is morally right or wrong
- AI can give different answers to the same question at different times
- To show you are paying attention, please select “Not sure” for this item
- AI reasoning is often unclear even to the people who built it
- AI uses only information verified by experts
- AI sees words and images the same way as a human does
- AI can learn things from personal data that users did not mean to share
- AI can influence decisions in hiring, lending, or policing
- AI decisions are always reviewed by humans before they are used
- AI is objective and unbiased

  * Accurate
  * Inaccurate
  * Not sure

**[AI use] How often have you used the following tools or services?**

– ChatGPT
– Google Gemini
– Microsoft Copilot
– Claude
– Grok
– DeepSeek
– Perplexity

  - Never
  - Only once or twice
  - About once a month
  - About once a week
  - Multiple times a week
  - Every day
  - Multiple times a day

**[Subjective AI understanding] How much do you agree or disagree with the following statements about AI (artificial intelligence)?**

– I understand the basics of how AI works
– I can explain how AI works to another person
– AI is a topic that people like me can understand

  - Strongly disagree
  - Disagree
  - Neither agree nor disagree
  - Agree
  - Strongly agree

**[Approval of AI tasks] How much do you approve or disapprove of using AI (artificial intelligence) for the following tasks:**

– Creating art
– Writing news stories
– Writing student papers
– Driving you in a car
– Diagnosing your medical problems
– Performing surgery on you
– Making financial decisions for you
– Identifying the best ways to sell you products

– Performing household chores for you
– Responding to emails for you
– Making travel arrangements for you

  - Strongly approve
  - Somewhat approve
  - Neither approve nor disapprove
  - Somewhat disapprove
  - Strongly disapprove

**[High-stakes reliance on AI] How willing would you be to rely on advice from an AI system for each of the following decisions?**

– Choosing a medical treatment
– Making a major financial decision
– Deciding how to vote on a ballot measure
– Interpreting a legal document or contract

  - Very willing
  - Somewhat willing
  - Not very willing
  - Not at all willing
  - I would not use AI for this

**[Confidence in AI to act in the public interest] How much confidence, if any, do you have in each of the following to act in the best interest of the public?**
**Artificial Intelligence (AI)**

  - A great deal
  - A fair amount
  - Not too much
  - None at all

**[Trust companies to use AI responsibly] How much do you trust companies to use artificial intelligence responsibly?**

  - Not at all
  - Not much
  - Some
  - A lot

**[Trust AI-written news] How much would you trust news or information that was written by AI (artificial intelligence)?**

- A lot
- Some
- Not too much
- Not at all

**[Generalized machine trust] Generally speaking, would you say that most machines can be trusted, or that you can’t be too careful in dealing with machines? On a scale from 1 to 10 (1 = “you can’t be too careful” and 10 = “most machines can be trusted”), would you say that…**

1 2 3 4 5 6 7 8 9 10

**[Interest in AI] How interested are you in the topic of AI (artificial intelligence)?**

- Extremely interested
- Very interested
- Somewhat interested
- Not very interested
- Not at all interested

**[AI emotions] How well do each of the following terms describe your feelings or emotions about AI (artificial intelligence)? Please answer on a scale from 1 to 10, where 1 is “Does not describe my feelings at all” and 10 is “Describes my feelings very well”.**

- Excited
- Worried

1 2 3 4 5 6 7 8 9 10

**[Health and science claims] Below are some statements about current affairs. To the best of your knowledge, how accurate is each of those statements?**

- Genetically modified foods have harmful effects that companies and the government are hiding
- Wind turbines can cause cancer
- Childhood vaccines can cause autism
- Covid-19 vaccines can cause infertility, making it more difficult to get pregnant
- Antibiotics are not effective against viruses
- Washing your hands with soap can prevent the spread of infectious diseases
- Fluoride in drinking water helps prevent tooth decay
- Ultraviolet light from the sun can cause skin cancer

- Accurate
- Inaccurate
- Not sure

**[Cognitive reflection] A farmer had 15 sheep and all but 8 died. How many are left?** __________

**[Conspiracy thinking] How much do you agree or disagree with the following statements?**

– Even though we live in a democracy, a few people will always run things anyway
– The people who really ‘run’ the country are not known to the voters
– Big events like wars, recessions, and the outcomes of elections are controlled by small groups of people who are working in secret against the rest of us
– Much of our lives are being controlled by plots hatched in secret places

- Strongly agree
- Somewhat agree
- Neither agree nor disagree
- Somewhat disagree
- Strongly disagree

**[Ideology] In general, do you think of yourself as...**

- Extremely liberal
- Liberal
- Slightly liberal
- Moderate, middle of the road
- Slightly conservative
- Conservative
- Extremely conservative

**[Party identification] Generally speaking, do you think of yourself as a...**

- Republican
- Democrat
- Independent
- Other

### [Education] What is the highest level of education you have completed?

- Grade 9 or less
- Some high school, did not graduate
- High school graduate (diploma, GED, or equivalent)
- Some college, no degree
- Associate degree (AA, AS)
- Bachelor’s degree (BA, BS)
- Graduate degree (master’s, PhD, or professional degree beyond bachelor’s)
  College degree in the analyses means a bachelor’s degree or higher.

### [Household income] What was the total combined income of your household for the past year?

- Under $25,000
- $25,000 to under $50,000
- $50,000 to under $75,000
- $75,000 to under $100,000
- $100,000 and over

### [Gender; race and ethnicity]

Provided by the sample vendor. Gender was recorded as female or male. Race and ethnicity were recorded as one of White, African American, Hispanic, Asian American, Native American, Pacific Islander, or Other; the last three are analyzed together as Other.

**Table SM-C.1. Health and science claims: response distributions**

| Item | Correct answer | Statement | Proportion correct | Proportion “Accurate” | Proportion “Not sure” |
| --- | --- | --- | --- | --- | --- |
| 1 | Inaccurate | Genetically modified foods have harmful effects that companies and the government are hiding | .21 | .49 | .31 |
| 2 | Inaccurate | Wind turbines can cause cancer | .53 | .14 | .33 |
| 3 | Inaccurate | Childhood vaccines can cause autism | .48 | .22 | .30 |
| 4 | Inaccurate | Covid-19 vaccines can cause infertility, making it more difficult to get pregnant | .38 | .24 | .38 |
| 5 | Accurate | Antibiotics are not effective against viruses | .36 | .36 | .21 |
| 6 | Accurate | Washing your hands with soap can prevent the spread of infectious diseases | .80 | .80 | .10 |
| 7 | Accurate | Fluoride in drinking water helps prevent tooth decay | .52 | .52 | .27 |
| 8 | Accurate | Ultraviolet light from the sun can cause skin cancer | .72 | .72 | .18 |

# D. Scoring and models

## D1. Signal detection indices

For each respondent, the hit rate ($H$) is the proportion of true items marked “Accurate,” and the false-alarm rate ($F$) is the proportion of false items marked “Accurate.” “Not sure” responses count in the denominator but not the numerator. Sensitivity is $d' = z(H) - z(F)$, and response bias is $c = -[z(H) + z(F)]/2$.

Both indices are undefined when $H$ or $F$ equals 0 or 1. For individual respondents, we therefore apply the log-linear correction, adding 0.5 to each count and 1 to each denominator. Sample-level values reported in the Results ($d' = 0.63$, $c = 0.22$) are computed from pooled rates and need no correction. Models with $d'$ or $c$ as outcomes or predictors use individual values.

## D2. Confirmatory factor models

All confirmatory models treat the items as ordered categorical and use WLSMV estimation. The main models use the 4,992 respondents who answered all 12 items. The answer keying model has two factors, one for the six true and one for the six false statements. The domain model has three factors: Capability (k1-k4), Mechanism (k5-k8), and Consequences (k9-k12). The four-factor model adds an orthogonal method factor on the six accurate-keyed items to the domain model. A solution is admissible if its latent covariance matrix is positive definite.

# E. Supplementary results

Tables and figures in this section follow the order of the Results section of the main manuscript and use the same headings.

## E1. Scale dimensionality

**Table SM-E1.1. Exploratory factor analysis: two-factor oblimin solution**

| Item | Domain | Correct answer | Accurate factor | Inaccurate factor |
|---|---|---|---|---|
| k1 | Capability | Accurate | .70 | −.02 |
| k2 | Capability | Accurate | .67 | −.23 |
| k3 | Capability | Inaccurate | −.11 | .83 |
| k4 | Capability | Inaccurate | .00 | .79 |
| k5 | Mechanism | Accurate | .67 | .16 |
| k6 | Mechanism | Accurate | .58 | .11 |
| k7 | Mechanism | Inaccurate | .05 | .81 |
| k8 | Mechanism | Inaccurate | .05 | .77 |

| Item | Domain | Correct answer | Accurate factor | Inaccurate factor |
|---|---|---|---|---|
| k9 | Consequences | Accurate | .76 | .07 |
| k10 | Consequences | Accurate | .78 | −.03 |
| k11 | Consequences | Inaccurate | .08 | .78 |
| k12 | Consequences | Inaccurate | −.04 | .78 |

*Note. Minimum-residual extraction on tetrachoric correlations, oblimin rotation, $N = 4,992$. Parallel analysis retained two dimensions. The two factors correlated .17 and accounted for 57.0% of the total variance. Across the 12 items, loadings correlated +.98 (Accurate factor) and −.97 (Inaccurate factor) with item keying.*

**Table SM-E1.2. Standardized loadings in the confirmatory keying and domain models**

| Item | Domain | Correct answer | Keying model | Domain model |
|---|---|---|---|---|
| k1 | Capability | Accurate | .68 | .39 |
| k2 | Capability | Accurate | .57 | .22 |
| k3 | Capability | Inaccurate | .78 | .68 |
| k4 | Capability | Inaccurate | .80 | .70 |
| k5 | Mechanism | Accurate | .74 | .52 |
| k6 | Mechanism | Accurate | .64 | .42 |
| k7 | Mechanism | Inaccurate | .83 | .75 |
| k8 | Mechanism | Inaccurate | .78 | .71 |
| k9 | Consequences | Accurate | .78 | .50 |
| k10 | Consequences | Accurate | .76 | .43 |
| k11 | Consequences | Inaccurate | .82 | .73 |
| k12 | Consequences | Inaccurate | .76 | .67 |

*Note. WLSMV with ordered indicators, $N = 4,992$. Each item loads on its keying factor in the keying model and on its domain factor in the domain model. All loadings $p < .001$. The two keying factors correlated .21 ($SE = .021$). The domain factors correlated 1.13 to 1.16, which makes that solution inadmissible.*

## E2. Robustness tests

**Table SM-E2.1. Structural results across samples, specifications, and weighting**

| Sample or specification | N | α | Keying CFI | Keying RMSEA | Factor r | One-factor CFI | Domain model | Same-keying / same-domain r |
|---|---|---|---|---|---|---|---|---|
| National sample | 4,992 | .76 | .947 | .066 | .21 | .649 | inadmissible | .54 / .09 |
| Attention check passers only | 4,337 | .79 | .943 | .071 | .39 | .760 | inadmissible | .53 / .18 |
| Agreement partialed out | 4,990 | — | .947 | .065 | .22 | .693 | inadmissible | .51 / .09 |

| Sample or specification | N | α | Keying CFI | Keying RMSEA | Factor r | One-factor CFI | Domain model | Same-keying / same-domain r |
|---|---|---|---|---|---|---|---|---|
| New Jersey sample | 1,561 | .76 | .948 | .061 | .35 | .733 | inadmissible | .49 / .15 |
| Post-stratification weights | 4,992 | .76 | .951 | .055 | .20 | .653 | inadmissible | .54 / .09 |

*Note. Keying CFI, RMSEA, and factor r refer to the two-factor keying model (WLSMV). The domain model has three factors, one per content domain; inadmissible means latent correlations above 1. Same-keying and same-domain r are mean correlations among the six domain-by-keying cells in Figure 1. In the agreement-partialed specification, each item is regressed on the rate of answering “Accurate” to the health and science claims; α is not defined for that specification. The weighted specification uses post-stratification weights: sampling weights in the confirmatory models and weighted covariances for α and the cell correlations. With weights, item difficulties (proportion correct) moved by at most .007.*

**Table SM-E2.2. Knowledge-subscale coefficients, unweighted and weighted**

| Outcome | Subscale | b, unweighted | b, weighted | Change (%) |
|---|---|---|---|---|
| Confidence in AI | AIKI-True | +.841*** | +.824*** | 2 |
| Confidence in AI | AIKI-False | −1.022*** | −1.026*** | 0 |
| Generalized machine trust (1–10) | AIKI-True | +1.677*** | +1.693*** | 1 |
| Generalized machine trust (1–10) | AIKI-False | −2.207*** | −2.313*** | 5 |
| Trust companies to use AI responsibly | AIKI-True | +.831*** | +.803*** | 3 |
| Trust companies to use AI responsibly | AIKI-False | −1.048*** | −1.033*** | 1 |
| Trust AI-written news | AIKI-True | +.847*** | +.841*** | 1 |
| Trust AI-written news | AIKI-False | −1.004*** | −.973*** | 3 |
| Approval of AI tasks | AIKI-True | +.954*** | +.960*** | 1 |
| Approval of AI tasks | AIKI-False | −1.388*** | −1.389*** | 0 |
| High-stakes reliance on AI | AIKI-True | +1.207*** | +1.223*** | 1 |
| High-stakes reliance on AI | AIKI-False | −1.215*** | −1.193*** | 2 |
| Excited about AI | AIKI-True | +3.041*** | +3.079*** | 1 |
| Excited about AI | AIKI-False | −3.030*** | −2.964*** | 2 |
| Worried about AI | AIKI-True | +.944*** | +1.072*** | 14 |
| Worried about AI | AIKI-False | +1.541*** | +1.407*** | 9 |
| Health and science: false claims accepted | AIKI-True | +.177*** | +.183*** | 3 |
| Health and science: false claims accepted | AIKI-False | −.092*** | −.082*** | 11 |
| Health and science: true claims rejected | AIKI-True | −.063*** | −.064*** | 1 |
| Health and science: true claims rejected | AIKI-False | +.073*** | +.071*** | 2 |

*Note. Unstandardized coefficients of the two subscales in each model of Figure 3 and Table SM-E5.1, from unweighted OLS and from design-based estimates with post-stratification weights (N = 4,916–4,992). Change is the absolute difference as a percentage of the unweighted coefficient. Every coefficient keeps its sign and significance.* *** $p < .001$.

## E3. Explaining the scale dimensions

The tables in this section address alternative explanations for the scale dimensions. Table SM-E3.1 examines item wording. The table shows the fit of the one-factor and two-factor keying models when each statement is removed in turn (leave-one-out analysis). The keying model fits far better in every case.

**Table SM-E3.1. Leave-one-out tests of the two-factor keying structure**

| Statement removed | One-factor CFI | One-factor RMSEA | Keying CFI | Keying RMSEA | Factor r |
| --- | --- | --- | --- | --- | --- |
| None (all 12 items) | .649 | .168 | .947 | .066 | .21 |
| True statement removed | | | | | |
| k1. AI content can be hard to distinguish from content produced by humans | .679 | .173 | .945 | .072 | .22 |
| k2. AI can be used to help diagnose diseases | .717 | .162 | .980 | .043 | .26 |
| k5. AI can give different answers to the same question at different times | .642 | .181 | .954 | .065 | .17 |
| k6. AI reasoning is often unclear even to the people who built it | .644 | .183 | .948 | .070 | .19 |
| k9. AI can learn things from personal data that users did not mean to share | .670 | .173 | .946 | .071 | .19 |
| k10. AI can influence decisions in hiring, lending, or policing | .706 | .164 | .955 | .065 | .23 |
| False statement removed | | | | | |
| k3. AI can reliably determine whether online information is true | .659 | .167 | .953 | .062 | .23 |
| k4. AI can determine what is morally right or wrong | .640 | .171 | .943 | .069 | .21 |
| k7. AI uses only information verified by experts | .620 | .172 | .939 | .070 | .20 |
| k8. AI sees words and images the same way as a human does | .632 | .173 | .946 | .067 | .20 |
| k11. AI decisions are always reviewed by humans before they are used | .618 | .174 | .940 | .070 | .19 |
| k12. AI is objective and unbiased | .646 | .172 | .946 | .068 | .22 |

*Note. Each row refits the one-factor and two-factor keying models after removing one statement. WLSMV with ordered indicators; $N = 4,992$ respondents who answered all 12 items. Factor r = correlation between the two keying factors. All keying models were admissible. In the full keying model, standardized loadings on the false-statement factor ranged from .76 to .83. False statements without an absolute qualifier, such as k4 and k12, loaded .80 and .76.*

Table SM-E3.2 examines careless responding. It compares respondents who passed and failed the attention check in the knowledge battery, which asked them to select “Not sure.” Those who failed accepted more false statements, but their answers did not form a reliable scale (alpha = −.07).

**Table SM-E3.2. Respondents who passed and failed the attention check**

| Variable | Passed (n = 4,459) | Failed (n = 683) | d |
|---|---|---|---|
| AIKI-12 total score (0-1) | .490 | .454 | +.14 |
| AIKI-True score (0-1) | .541 | .536 | +.02 |
| AIKI-False score (0-1) | .435 | .371 | +.18 |
| “Accurate” rate on false AI items (0-1) | .262 | .517 | −.80 |
| “Not sure” rate on AI items (0-1) | .292 | .108 | +.61 |
| Health and science: false claims accepted (0-1) | .244 | .455 | −.73 |
| Confidence in AI (1–4) | 2.30 | 2.70 | −.39 |
| Generalized machine trust (1–10) | 5.08 | 6.32 | −.48 |
| High-stakes reliance on AI (1–5) | 2.65 | 3.22 | −.46 |
| Subjective AI understanding (1–5) | 3.37 | 3.51 | −.14 |
| AI use frequency (0–6) | 2.71 | 3.27 | −.25 |
| Age (years) | 47.8 | 38.3 | +.51 |

*Note. d = Cohen’s d (passed minus failed). All differences except AIKI-True are significant at $p < .001$. Alpha on complete cases was .79 among those who passed (n = 4,337) and −.07 among those who failed (n = 647).*

Table SM-E3.3 examines uncertainty. It separates giving a definite answer from the accuracy of definite answers, and tests the keying structure on each. Willingness to answer forms a single factor, while the two-factor keying structure appears in the accuracy of definite answers.

**Table SM-E3.3. Two-stage test of the keying structure: definite answers and their accuracy**

| Items scored as | One-factor CFI | One-factor RMSEA | Keying CFI | Keying RMSEA | Factor r |
|---|---|---|---|---|---|
| Scored items (“Not sure” = incorrect) | .649 | .168 | .947 | .066 | .21 |
| Stage 1: definite answer vs. “Not sure” | .997 | .021 | .998 | .018 | .97 |
| Stage 2: correct, given a definite answer | .755 | .145 | .953 | .064 | −.33 |

*Note. Stage 1 codes each answer as definite (“Accurate” or “Inaccurate”) or uncertain (“Not sure”). Stage 2 codes each definite answer as correct or incorrect and treats “Not sure” as missing. WLSMV with ordered indicators and pairwise deletion; N = 4,992 respondents who answered all 12 items (4,628 in stage 2, which excludes the 364 who answered “Not sure” to all 12). Factor r = correlation between the two keying factors. All keying models were admissible. In stage 2 the factors correlate negatively: among definite answers, respondents who answered true statements correctly tended to answer false ones incorrectly.*

## E4. Differential predictors: AI interest and analytical thinking

**Table SM-E4.1. Predictors of the two subscales and the AIKI-12 total (OLS)**

| Predictor | AIKI-True b | AIKI-True β | AIKI-False b | AIKI-False β | AIKI-12 b | AIKI-12 β |
|---|---|---|---|---|---|---|
| Female | −.046*** | −.14 | −.027** | −.08 | −.037*** | −.14 |
| Age (per decade) | +.017*** | +.10 | +.004 | +.02 | +.010*** | +.08 |
| College degree | +.032** | +.10 | +.079*** | +.22 | +.057*** | +.22 |
| Income (1–5) | +.012*** | +.05 | +.019*** | +.07 | +.015*** | +.08 |
| Black | −.041** | −.12 | −.101*** | −.28 | −.072*** | −.28 |
| Hispanic | −.023* | −.07 | −.054*** | −.15 | −.039*** | −.15 |
| Asian American | −.020 | −.06 | −.080*** | −.23 | −.050** | −.19 |
| Other race/ethnicity | −.008 | −.02 | +.021 | +.06 | +.004 | +.02 |
| Democrat | +.008 | +.02 | +.034** | +.09 | +.023** | +.09 |
| Republican | −.006 | −.02 | −.016 | −.05 | −.008 | −.03 |
| Ideology (conservative) | −.009** | −.05 | −.012*** | −.06 | −.011*** | −.07 |
| Interest in AI (1–5) | +.061*** | +.25 | −.041*** | −.16 | +.009* | +.05 |
| AI use frequency (0–6) | +.009*** | +.06 | −.017*** | −.11 | −.004 | −.04 |
| AI tools used (0–7) | +.011*** | +.06 | +.011** | +.05 | +.011*** | +.08 |
| Cognitive reflection | +.076*** | +.23 | +.107*** | +.30 | +.091*** | +.35 |
| $R^2$ | .169 | | .107 | | .115 | |
| N | 5,039 | | 5,034 | | 4,963 | |

*Note. Outcomes are proportions correct (0–1). $b$ = unstandardized coefficient; $\beta$ = standardized coefficient, with binary predictors left as 0/1, as in Figure 2. AI use frequency is the highest frequency reported across seven AI tools; AI tools used counts the tools used at least once. The AIKI-12 model has a smaller N because it requires answers to all 12 items. Difference tests: regressing AIKI-False minus AIKI-True on the same predictors, among respondents who answered all 12 items ($N = 4,963$), shows that a college degree ($b = .052$, $p < .001$) and cognitive reflection ($b = .028$, $p = .025$) predict AIKI-False more strongly than AIKI-True. * $p < .05$, ** $p < .01$, *** $p < .001$. Reference categories: male, no college degree, White, Independent or other.*

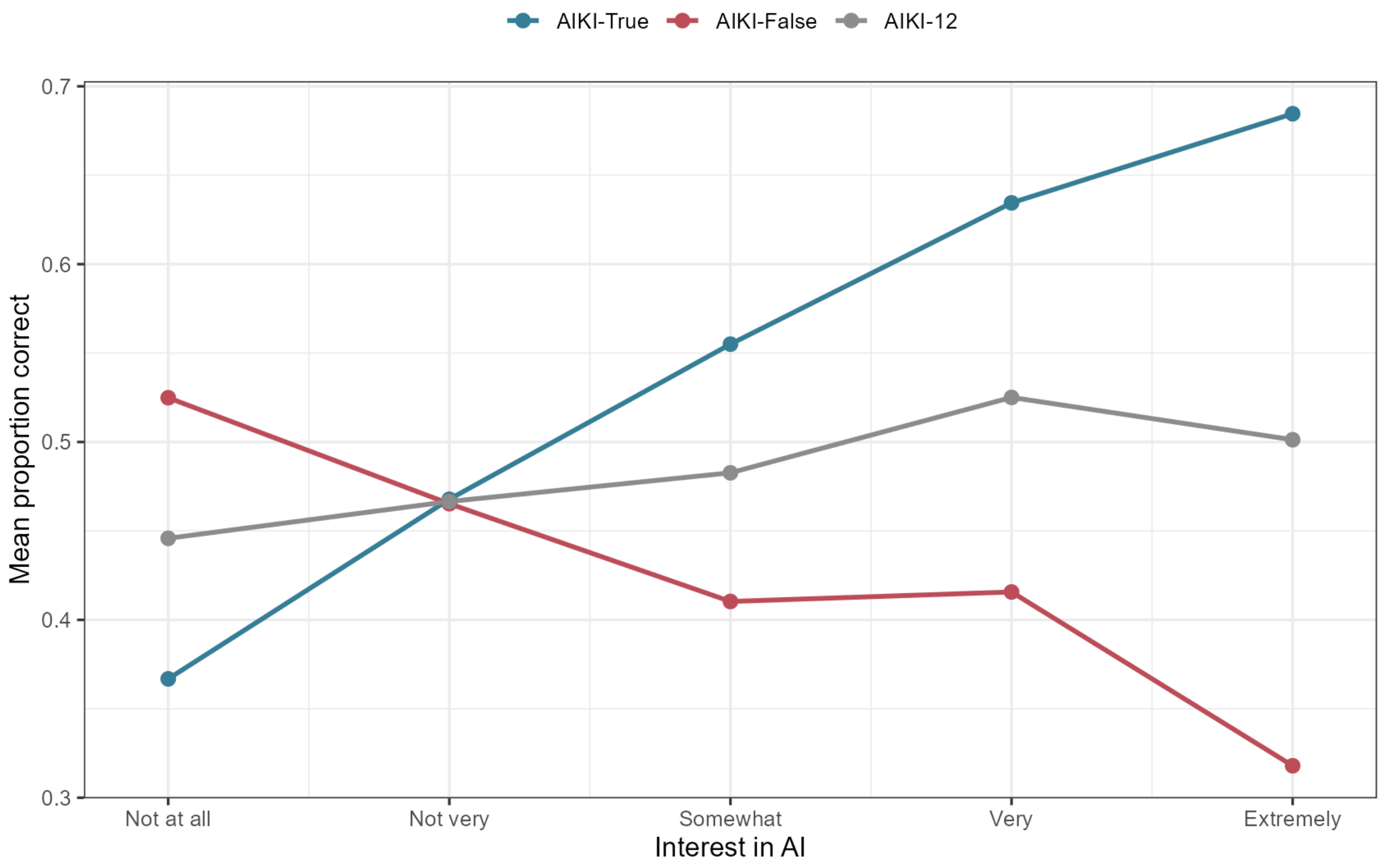

*Figure SM-E4.2. Mean knowledge scores by interest in AI. The total score (gray) is nearly flat because the two subscales move in opposite directions.*

**Table SM-E4.3. Cognitive reflection and AI engagement as predictors of sensitivity ($d'$) and response bias (c)**

| Predictor | $d'$ unadjusted | $d'$ adjusted | c unadjusted | c adjusted |
| --- | --- | --- | --- | --- |
| Cognitive reflection | +.54*** | +.44*** | +.02 | +.02 |
| Interest in AI (1–5) | −.09*** | −.05*** | −.28*** | −.20*** |
| AI use frequency (0–6) | −.06*** | −.05*** | −.14*** | −.05*** |
| AI tools used (0–7) | −.02* | +.05*** | −.15*** | −.01 |
| Female | | −.00 | | +.13*** |
| Age (per decade) | | +.11*** | | +.01 |
| College degree | | +.13*** | | −.02 |
| Income (1–5) | | +.04*** | | −.01 |
| Black | | −.31*** | | −.05 |
| Hispanic | | −.17*** | | −.03 |
| Asian American | | −.11 | | −.01 |
| Other race/ethnicity | | +.04 | | +.04 |
| Democrat | | −.02 | | −.03 |

| Predictor | $d'$ unadjusted | $d'$ adjusted | c unadjusted | c adjusted |
| --- | --- | --- | --- | --- |
| Republican | | −.18*** | | −.07** |
| Ideology (conservative) | | −.03*** | | +.01 |
| $R^2$ | | .160 | | .263 |
| N | | 5,121 | | 5,121 |

*Note. Unstandardized OLS coefficients. Lower c means a greater readiness to answer “Accurate.” Unadjusted: each of the first four predictors in a separate model, as reported in the text. Adjusted: all predictors from Table SM-E4.1 entered together.* * $p < .05$, ** $p < .01$, *** $p < .001$. *Reference categories: male, no college degree, White, Independent or other.*

## E5. Cross-domain patterns: Health and science knowledge

**Table SM-E5.1. Predictors of responses to false and true health and science claims (OLS)**

| Predictor | False claims rated “Accurate” | | | True claims rated “Inaccurate” | | |
| --- | --- | --- | --- | --- | --- | --- |
| | b | SE | β | b | SE | β |
| AIKI-True | +.177*** | .012 | +.19 | −.063*** | .010 | −.09 |
| AIKI-False | −.092*** | .011 | −.11 | +.073*** | .009 | +.12 |
| Conspiracy thinking | +.082*** | .004 | +.25 | +.016*** | .003 | +.07 |
| Female | +.013 | .008 | +.02 | −.033*** | .006 | −.07 |
| Age (years) | −.003*** | <.001 | −.16 | −.001*** | <.001 | −.11 |
| College degree | −.014 | .010 | −.02 | −.001 | .008 | −.00 |
| Income (1–5) | −.003 | .003 | −.01 | +.003 | .003 | +.02 |
| Black | +.075*** | .013 | +.08 | +.028** | .011 | +.04 |
| Hispanic | +.040*** | .010 | +.06 | +.015 | .008 | +.03 |
| Asian American | −.016 | .018 | −.01 | +.003 | .015 | +.00 |
| Other race/ethnicity | +.026 | .019 | +.02 | +.008 | .015 | +.01 |
| Democrat | +.019* | .010 | +.03 | +.015 | .008 | +.03 |
| Republican | +.092*** | .010 | +.14 | +.032*** | .008 | +.07 |
| Ideology (conservative) | +.014*** | .003 | +.08 | +.002 | .002 | +.02 |
| $R^2$ | .194 | | | .044 | | |
| N | 4,958 | | | 4,958 | | |

*Note. Two models with the same predictors and respondents. The outcomes are the proportion of the four false claims rated “Accurate” and the proportion of the four true claims rated “Inaccurate” (0–1). b = unstandardized coefficient; β = coefficient with all variables standardized.* * $p < .05$, ** $p < .01$, *** $p < .001$. *Reference categories: male, no college degree, White, Independent or other.*

## E6. Correlates and outcomes: Trust, approval, and concern

**Table SM-E6.1. Standardized coefficients for the two subscales, with and without controls**

| Criterion | True, no controls | False, no controls | True, demographics only | False, demographics only | True, demog. + reflection | False, demog. + reflection | True, demog. + agreement | False, demog. + agreement |
| --- | --- | --- | --- | --- | --- | --- | --- | --- |
| Confidence in AI | +.27*** | −.36*** | +.22*** | −.34*** | +.22*** | −.34*** | +.19*** | −.34*** |
| Generalized machine trust | +.21*** | −.30*** | +.15*** | −.29*** | +.15*** | −.28*** | +.12*** | −.29*** |
| Trust companies to use AI responsibly | +.28*** | −.39*** | +.23*** | −.38*** | +.23*** | −.38*** | +.21*** | −.38*** |
| Trust AI-written news | +.29*** | −.37*** | +.23*** | −.36*** | +.24*** | −.36*** | +.20*** | −.36*** |
| Approval of AI tasks | +.29*** | −.46*** | +.24*** | −.44*** | +.24*** | −.43*** | +.21*** | −.44*** |
| High-stakes reliance on AI | +.31*** | −.35*** | +.26*** | −.33*** | +.26*** | −.32*** | +.23*** | −.32*** |
| Excited about AI | +.32*** | −.34*** | +.26*** | −.33*** | +.26*** | −.32*** | +.24*** | −.33*** |
| Worried about AI | +.10*** | +.19*** | +.11*** | +.18*** | +.11*** | +.18*** | +.08*** | +.18*** |

*Note. Each pair of columns is one model with both subscales entered together; the criterion and subscales are standardized. No controls: the models in Figure 3. + demographics: gender, age, education, income, race and ethnicity, party, and ideology. + reflection: demographics plus cognitive reflection. + agreement: demographics plus the rate of answering “Accurate” to the health and science claims. Coefficients for the controls are not shown.* $N = 4,893–4,992$. *** $p < .001$.

Table SM-E6.2 shows how each scale item relates to trust, approval, and reliance (correlations in the first 3 columns), and how the subscale coefficients change when that item is removed (leave-one-out analysis betas in the last three columns). Removing any single statement leaves the coefficients largely unchanged.

**Table SM-E6.2. Item-level associations with trust, approval, and reliance**

| Item | r Trust | r Approval | r Reliance | β Trust | β Approval | β Reliance |
| --- | --- | --- | --- | --- | --- | --- |
| AIKI-True, all six items | .25 | .22 | .26 | .31 | .29 | .31 |

| Item | r Trust | r Approval | r Reliance | β Trust | β Approval | β Reliance |
|---|---|---|---|---|---|---|
| k1. AI content can be hard to distinguish from content produced by humans | .15 | .11 | .14 | .31 | .30 | .32 |
| k2. AI can be used to help diagnose diseases | .38 | .38 | .37 | .26 | .23 | .26 |
| k5. AI can give different answers to the same question at different times | .07 | .05 | .10 | .32 | .30 | .32 |
| k6. AI reasoning is often unclear even to the people who built it | .06 | .06 | .07 | .33 | .29 | .33 |
| k9. AI can learn things from personal data that users did not mean to share | .11 | .08 | .13 | .32 | .30 | .32 |
| k10. AI can influence decisions in hiring, lending, or policing | .22 | .20 | .23 | .30 | .27 | .29 |
| AIKI-False, all six items | −.38 | −.42 | −.30 | −.43 | −.46 | −.35 |
| k3. AI can reliably determine whether online information is true | −.31 | −.33 | −.26 | −.42 | −.45 | −.34 |
| k4. AI can determine what is morally right or wrong | −.32 | −.38 | −.28 | −.41 | −.43 | −.33 |
| k7. AI uses only information verified by experts | −.25 | −.27 | −.19 | −.43 | −.46 | −.35 |
| k8. AI sees words and images the same way as a human does | −.27 | −.31 | −.20 | −.42 | −.45 | −.34 |
| k11. AI decisions are always reviewed by humans before they are used | −.23 | −.26 | −.18 | −.43 | −.46 | −.35 |
| k12. AI is objective and unbiased | −.27 | −.27 | −.21 | −.42 | −.46 | −.35 |

*Note. $r$ = correlation of answering the item correctly with each outcome. $β$ = standardized coefficient of the item’s subscale, recomputed without that item, in a model with both subscales (as in Figure 3); the first row of each panel uses all six items. Trust = mean of the four standardized trust variables, standardized again. $N = 4,897$ respondents with complete data on all 12 items, the four trust variables, approval, and reliance; unweighted.*

Table SM-E6.3 separates each subscale into two stages: giving a definite answer, and the accuracy of those definite answers. The negative associations with AIKI-False come from accuracy, while the weaker positive associations with AIKI-True reflect both stages.

**Table SM-E6.3. Two-stage models: definite answers and their accuracy as predictors (standardized OLS coefficients)**

| Criterion | AIKI-True | AIKI-False | True: definite | True: accuracy | False: definite | False: accuracy |
|---|---|---|---|---|---|---|
| Confidence in AI | +.13*** | −.43*** | +.05** | +.05*** | +.04* | −.47*** |
| Generalized machine trust | +.11*** | −.35*** | +.09*** | +.00 | +.03 | −.40*** |
| Trust companies to use AI responsibly | +.15*** | −.46*** | +.06*** | +.08*** | −.01 | −.48*** |
| Trust AI-written news | +.15*** | −.44*** | +.07*** | +.06*** | +.04* | −.49*** |

| Criterion | AIKI-True | AIKI-False | True: definite | True: accuracy | False: definite | False: accuracy |
| --- | --- | --- | --- | --- | --- | --- |
| Approval of AI tasks | +.20*** | −.49*** | +.12*** | +.06*** | +.04** | −.56*** |
| High-stakes reliance on AI | +.19*** | −.41*** | +.14*** | +.07*** | +.02 | −.46*** |
| Excited about AI | +.19*** | −.40*** | +.11*** | +.07*** | +.06*** | −.47*** |
| Worried about AI | +.10*** | +.19*** | +.04* | +.10*** | +.06** | +.19*** |

*Note. The first two columns repeat the Figure 3 models on the same respondents. The last four come from one model per criterion with both stages of both subscales. Definite = share of the subscale’s six statements answered “Accurate” or “Inaccurate” rather than “Not sure”; accuracy = share of those definite answers that were correct. Each subscale score is the product of the two. The models exclude 514 respondents who answered “Not sure” to all six statements on a subscale, for whom accuracy is undefined; with them included, the AIKI-True coefficients are the same or larger (+.10 to +.32; Figure 3). Entering definite answers once, across all 12 statements, gives the same accuracy coefficients. $N$ = 4,414–4,478; unweighted.* * $p < .05$, ** $p < .01$, *** $p < .001$.

Table SM-E6.4 uses the signal detection indices as predictors. Across respondents, sensitivity ($d'$) correlates .54 with AIKI-True and .62 with AIKI-False, while bias ($c$) correlates −.81 with AIKI-True and .25 with AIKI-False. Respondents with more positive views of AI were more ready to call claims about AI accurate (lower $c$) and less able to tell true claims from false ones (lower $d'$). Worry about AI was linked to higher sensitivity. These associations held with demographics and cognitive reflection controlled.

**Table SM-E6.4. Scale sensitivity ($d'$) and response bias ($c$) as predictors (standardized OLS coefficients)**

| Criterion | Sensitivity ($d'$) | Response bias ($c$) | $d'$, with controls | $c$, with controls | $R^2$, $d'$ and $c$ | $R^2$, two subscales |
| --- | --- | --- | --- | --- | --- | --- |
| Confidence in AI | −.25*** | −.44*** | −.24*** | −.39*** | .26 | .17 |
| Generalized machine trust | −.23*** | −.35*** | −.22*** | −.30*** | .18 | .11 |
| Trust companies to use AI responsibly | −.24*** | −.44*** | −.25*** | −.39*** | .26 | .20 |
| Trust AI-written news | −.25*** | −.46*** | −.25*** | −.41*** | .29 | .19 |
| Approval of AI tasks | −.31*** | −.48*** | −.28*** | −.42*** | .34 | .26 |
| High-stakes reliance on AI | −.21*** | −.47*** | −.19*** | −.41*** | .27 | .19 |
| Excited about AI | −.22*** | −.48*** | −.20*** | −.41*** | .29 | .19 |
| Worried about AI | +.20*** | −.03 | +.20*** | −.03 | .04 | .05 |

*Note. One model per criterion with $d'$ and $c$ entered together; the criterion and both indices are standardized. Controls: gender, age, education, income, race and ethnicity, party, ideology, and cognitive reflection, as in Table SM-E6.1; their coefficients are not shown. $d'$ and $c$ are computed for each respondent with the log-linear correction (Section D1). Lower $c$ means a greater readiness to answer “Accurate.” The two indices are nearly uncorrelated ($r = .05$). The $R^2$ columns refer to the models without controls; the last gives $R^2$ for the two subscales entered together, as in Figure 3, on the same respondents. Adding the “Not sure” rate raises $R^2$ by .02 or less; the $d'$ coefficients change by .03 or less and the $c$ coefficients by .10 or less. $N$ = 4,916–4,992 without controls and 4,893–4,969 with controls, among respondents who answered all 12 items; unweighted.* * $p < .05$, ** $p < .01$, *** $p < .001$.

## E7. AI knowledge and AI trust

### Table SM-E7.1. Quadratic models of trust on the AIKI-12 total (OLS)

| Criterion | Total | $Total^2$ | $R^2$ | $Total^2$, subscales controlled | Reduction | N |
| --- | --- | --- | --- | --- | --- | --- |
| Confidence in AI | +2.79*** | −3.28*** | .076 | −2.38*** | 27% | 4,986 |
| Generalized machine trust | +2.11*** | −2.55*** | .048 | −1.81*** | 29% | 4,916 |
| Trust companies to use AI responsibly | +2.71*** | −3.25*** | .078 | −2.28*** | 30% | 4,983 |
| Trust AI-written news | +2.87*** | −3.36*** | .079 | −2.40*** | 29% | 4,987 |

*Note. Each trust variable is standardized, and the AIKI-12 total is the proportion correct (0–1). Total, $Total^2$, and $R^2$ come from models with the linear and quadratic terms only. The fifth column adds both subscales as linear terms. Reduction is the decline in the absolute size of the quadratic coefficient.* *** $p < .001$.

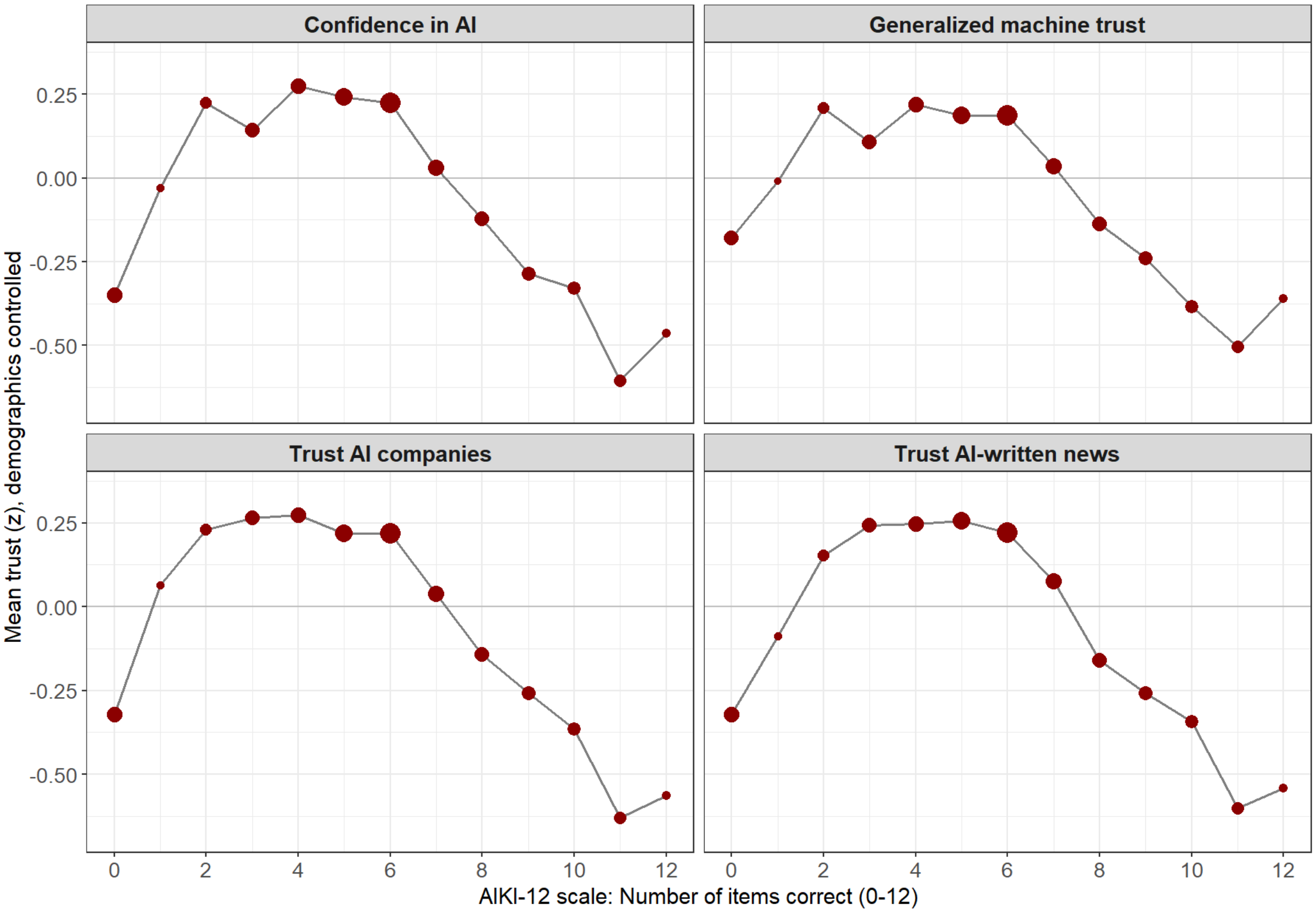

*Figure SM-E7.2. Figure 4 with demographics controlled: mean standardized trust by number of AIKI-12 items correct, predicted at the sample means of gender, age, education, income, race and ethnicity, party, and ideology. Point size scales with the number of respondents at each score.*

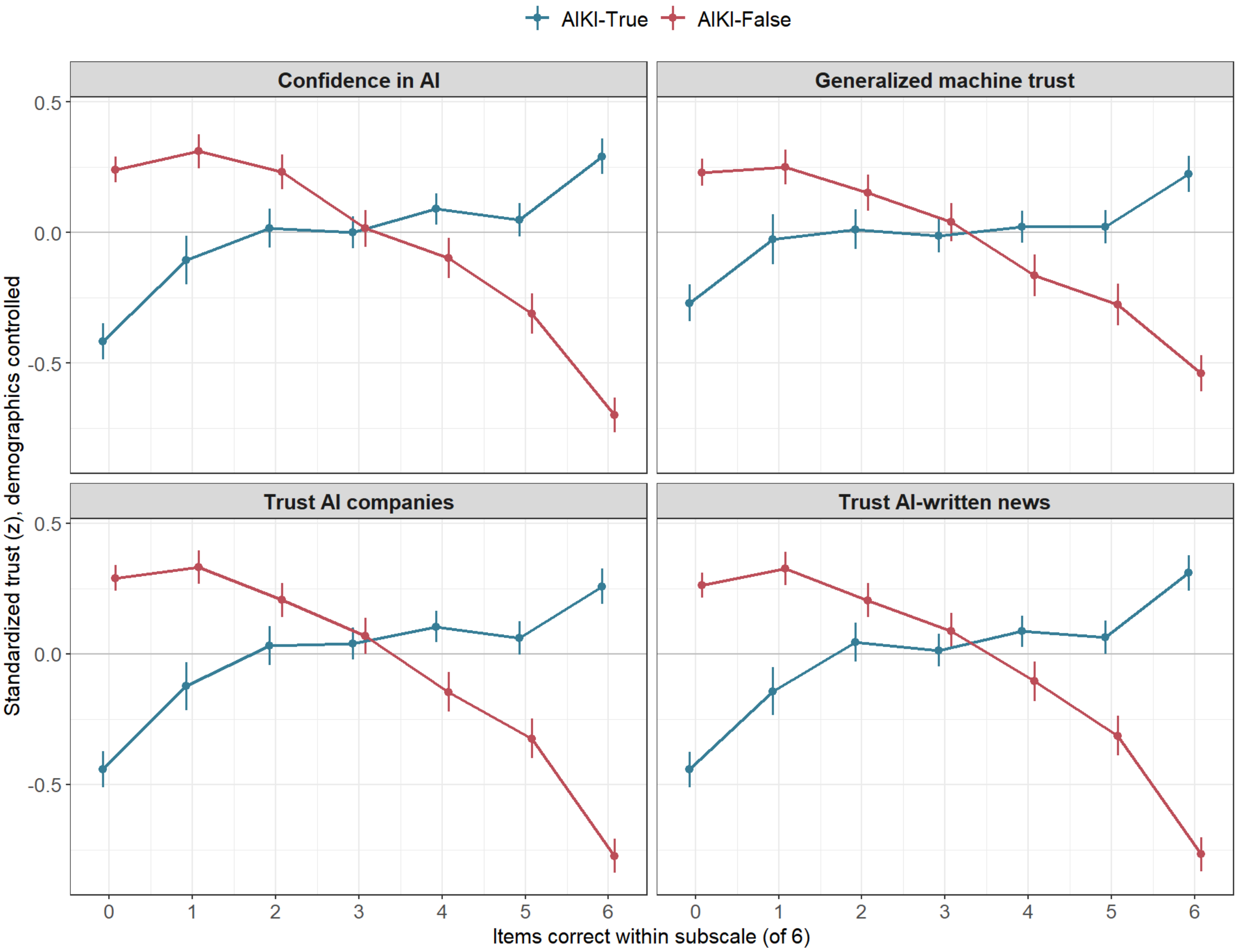

*Figure SM-E7.3. Figure 5 with demographics controlled: standardized trust by number of items correct within each subscale, predicted at the sample means of the same controls, with 95% CIs. Blue: AIKI-True; red: AIKI-False.*

# Supplementary Materials References

Angwin, J., Larson, J., Mattu, S., & Kirchner, L. (2016, May 23). Machine bias. *ProPublica*. https://www.propublica.org/article/machine-bias-risk-assessments-in-criminal-sentencing

Brown, T. B., Mann, B., Ryder, N., Subbiah, M., Kaplan, J., Dhariwal, P., Neelakantan, A., Shyam, P., Sastry, G., Askell, A., Agarwal, S., Herbert-Voss, A., Krueger, G., Henighan, T., Child, R., Ramesh, A., Ziegler, D. M., Wu, J., Winter, C., … Amodei, D. (2020). Language models are few-shot learners. *Advances in Neural Information Processing Systems*, *33*, 1877–1901.

Buolamwini, J., & Gebru, T. (2018). Gender Shades: Intersectional Accuracy Disparities in Commercial Gender Classification. *Proceedings of Machine Learning Research*, *81*, 77–91.

Caliskan, A., Bryson, J. J., & Narayanan, A. (2017). Semantics derived automatically from language corpora contain human-like biases. *Science*, *356*(6334), 183–186. https://doi.org/10.1126/science.aal4230

Esteva, A., Kuprel, B., Novoa, R. A., Ko, J., Swetter, S. M., Blau, H. M., & Thrun, S. (2017). Dermatologist-level classification of skin cancer with deep neural networks. *Nature*, *542*(7639), 115–118. https://doi.org/10.1038/nature21056

Fuster, A., Goldsmith-Pinkham, P., Ramadorai, T., & Walther, A. (2022). Predictably unequal? The effects of machine learning on credit markets. *The Journal of Finance*, *77*(1), 5–47. https://doi.org/10.1111/jofi.13090

Geirhos, R., Rubisch, P., Michaelis, C., Bethge, M., Wichmann, F. A., & Brendel, W. (2019). ImageNet-trained CNNs are biased towards texture; increasing shape bias improves accuracy and robustness. *International Conference on Learning Representations*.

Gorwa, R., Binns, R., & Katzenbach, C. (2020). Algorithmic content moderation: Technical and political challenges in the automation of platform governance. *Big Data & Society*, *7*(1), 2053951719897945. https://doi.org/10.1177/2053951719897945

Green, B. (2022). The flaws of policies requiring human oversight of government algorithms. *Computer Law & Security Review*, *45*, 105681. https://doi.org/10.1016/j.clsr.2022.105681

Guo, Z., Schlichtkrull, M., & Vlachos, A. (2022). A survey on automated fact-checking. *Transactions of the Association for Computational Linguistics*, *10*, 178–206. https://doi.org/10.1162/tacl_a_00454

Holtzman, A., Buys, J., Du, L., Forbes, M., & Choi, Y. (2020). The curious case of neural text degeneration. *International Conference on Learning Representations*.

Kosinski, M., Stillwell, D., & Graepel, T. (2013). Private traits and attributes are predictable from digital records of human behavior. *Proceedings of the National Academy of Sciences*, *110*(15), 5802–5805. https://doi.org/10.1073/pnas.1218772110

Kreps, S., McCain, R. M., & Brundage, M. (2022). All the News That’s Fit to Fabricate: AI-Generated Text as a Tool of Media Misinformation. *Journal of Experimental Political Science*, *9*(1), 104–117. https://doi.org/10.1017/XPS.2020.37

Krügel, S., Ostermaier, A., & Uhl, M. (2023). ChatGPT’s inconsistent moral advice influences users’ judgment. *Scientific Reports*, *13*(1), 4569. https://doi.org/10.1038/s41598-023-31341-0

Lipton, Z. C. (2018). The mythos of model interpretability. *Communications of the ACM*, *61*(10), 36–43. https://doi.org/10.1145/3233231

Lum, K., & Isaac, W. (2016). To predict and serve? *Significance*, *13*(5), 14–19. https://doi.org/10.1111/j.1740-9713.2016.00960.x

Markus, A., Carolus, A., & Wienrich, C. (2025). Objective measurement of AI literacy: Development and validation of the AI competency objective scale (AICOS). *Computers and Education: Artificial Intelligence*, *9*, 100485. https://doi.org/10.1016/j.caeai.2025.100485

Markus, A., Carolus, A., & Wienrich, C. (2026). How to measure AI literacy (fast): Development and norming of the AI competence objective scale short version (AICOS-S). *Computers in Human Behavior: Artificial Humans*, *8*, 100298. https://doi.org/10.1016/j.chbah.2026.100298

McKinney, S. M., Sieniek, M., Godbole, V., Godwin, J., Antropova, N., Ashrafian, H., Back, T., Chesus, M., Corrado, G. S., Darzi, A., Etemadi, M., Garcia-Vicente, F., Gilbert, F. J., Halling-Brown, M., Hassabis, D., Jansen, S., Karthikesalingam, A., Kelly, C. J., King, D., … Shetty, S. (2020). International evaluation of an AI system for breast cancer screening. *Nature*, *577*(7788), 89–94. https://doi.org/10.1038/s41586-019-1799-6

Nightingale, S. J., & Farid, H. (2022). AI-synthesized faces are indistinguishable from real faces and more trustworthy. *Proceedings of the National Academy of Sciences*, *119*(8), e2120481119. https://doi.org/10.1073/pnas.2120481119

Raghavan, M., Barocas, S., Kleinberg, J., & Levy, K. (2020). Mitigating bias in algorithmic hiring: Evaluating claims and practices. *Proceedings of the 2020 Conference on Fairness, Accountability, and Transparency*, 469–481. https://doi.org/10.1145/3351095.3372828

Rudin, C. (2019). Stop explaining black box machine learning models for high stakes decisions and use interpretable models instead. *Nature Machine Intelligence*, *1*(5), 206–215. https://doi.org/10.1038/s42256-019-0048-x

Scherrer, N., Shi, C., Feder, A., & Blei, D. (2023). Evaluating the moral beliefs encoded in LLMs. *Advances in Neural Information Processing Systems*, *36*, 51778–51809. https://doi.org/10.52202/075280-2256

Sclar, M., Choi, Y., Tsvetkov, Y., & Suhr, A. (2024). Quantifying language models’ sensitivity to spurious features in prompt design or: How I learned to start worrying about prompt formatting. *International Conference on Learning Representations*.

Soto-Sanfiel, M. T., Angulo-Brunet, A., & Lutz, C. (2025). The scale of artificial intelligence literacy for all (SAIL4ALL): Assessing knowledge of artificial intelligence in all adult populations. *Humanities and Social Sciences Communications*, *12*(1), 1618. https://doi.org/10.1057/s41599-025-05978-3

Turpin, M., Michael, J., Perez, E., & Bowman, S. (2023). Language models don’t always say what they think: Unfaithful explanations in chain-of-thought prompting. *Advances in Neural Information Processing Systems*, *36*, 74952–74965. https://doi.org/10.52202/075280-3275